\documentclass[pdflatex,sn-mathphys-num,fleqn]{sn-jnl}

\usepackage{graphicx}%
\usepackage{multirow}%
\usepackage{amsmath,amssymb,amsfonts}%
\usepackage{amsthm}%
\usepackage{enumitem}
\usepackage{mathrsfs}%
\usepackage[title]{appendix}%
\usepackage{xcolor}%
\usepackage{textcomp}%
\usepackage{manyfoot}%
\usepackage{booktabs}%
\usepackage{algorithm}%
\usepackage{algorithmicx}%
\usepackage{algpseudocode}%
\usepackage{listings}%
\usepackage{array}
\usepackage{tabularx}
\usepackage{ragged2e}

\theoremstyle{thmstyleone}%
\theoremstyle{thmstyletwo}%

\theoremstyle{thmstylethree}%

\begin{document}

\title[AtomClusterForge]{Geometric construction of atomic clusters: a unified shell formalism implemented in AtomClusterForge}


\author[]{\fnm{Silvia} \sur{Fasce}}\email{silvia.fasce@edu.unige.it}

\author[]{\fnm{Mattia Piero} \sur{Rossi}}\email{mattiapiero.rossi@edu.unige.it}

\author*[]{\fnm{Diana} \sur{Nelli}}\email{diana.nelli@edu.unige.it}

\author*[]{\fnm{Riccardo} \sur{Ferrando}}\email{riccardo.ferrando@unige.it}

\affil[]{\orgdiv{Department of Physics}, \orgname{University of Genoa}, \orgaddress{\street{Via Dodecaneso 33}, \city{Genoa}, \postcode{16146}, \country{Italy}}}


\abstract{We extend a geometric formalism developed for icosahedral aggregates to provide a unified description of shell construction and assembly across several structural families. Individual shells are obtained by cutting and folding nets from two-dimensional lattices, and shell sequences within each family are represented by paths on the corresponding lattice. The approach is generalized to decahedral, octahedral, tetrahedral, rhombic dodecahedral, and cubic geometries. It recovers standard packing sequences as special cases and accommodates generalized shell architectures, with atomic species, nearest-neighbor distances, and truncations specified separately for each shell. The formalism is implemented in the AtomClusterForge software, which also groups symmetry-equivalent atomic sites to support subsequent chemical decoration preserving the cluster symmetry. In addition, we present complementary geometric methods that do not rely on shell-by-shell assembly. These methods generate asymmetric singly twinned clusters, fivefold twins with separately controlled sectors, asymmetric FCC truncated octahedra, and BCC@FCC core–shell architectures with independent truncations of the core and FCC pyramids. 
These constructions provide reference structures and initial configurations for atomistic simulations, enabling systematic investigation of cluster architecture, composition, and asymmetry. The resulting structural models can also support the interpretation of transmission electron microscopy images and inform the design of new nanomaterials.}



\maketitle

\section{Introduction}\label{sec1}

The construction of atomic clusters with well-defined geometry is a basic requirement for investigating their structural properties. Finite aggregates can adopt a variety of crystalline and multiply twinned motifs, whose occurrence depends on the interplay of energetic, thermodynamic, and kinetic effects \cite{Baletto2005rmp}. Geometric models provide reference structures for interpreting electron microscopy images and serve as starting configurations for atomistic calculations, including structural relaxations based on density functional theory (DFT). Such models are particularly useful when cluster size, surface truncations, internal architecture, and chemical composition need to be varied in a controlled manner. Systematic control of these variables supports both the investigation of established structural families and the exploration of less conventional arrangements.

Different structural families naturally suggest different construction strategies. Crystalline clusters can be obtained as finite fragments of a bulk lattice, whereas twinned structures require the combination of differently oriented crystalline domains. Alternatively, many clusters can be described as assemblies of concentric atomic shells. In this latter description, the geometry of each shell and the sequence in which shells are assembled become distinct ingredients of the construction. This distinction is especially useful for multi-component aggregates, where the atomic species and characteristic interatomic distances can differ between successive shells.   

In our previous work \cite{Canestrari2025ncomms}, a general shell-based description was developed for icosahedral aggregates, connecting the construction of Caspar and Klug \cite{Caspar1962cshs}, originally introduced for viral capsids, with the packing of spheres proposed by Mackay \cite{Mackay1962ac}. In this approach, individual shells are associated with points of a two-dimensional hexagonal lattice, and multi-shell structures are represented by paths connecting these points. The resulting framework includes achiral and chiral shells, as well as generalized anti-Mackay arrangements, which extend the single-shell anti-Mackay construction \cite{Northby1984prl,Bochicchio2010nl}. The assembly of shells is related to the size mismatch between particles in different shells \cite{Canestrari2025ncomms}. It thus provides a natural starting point for applying shell-based constructions to other cluster geometries.

Here we extend the shell-by-shell construction to other geometric families -- decahedral, octahedral, tetrahedral, rhombic dodecahedral, and cubic -- thus providing a unified theoretical framework. The recovery of standard Marks decahedra and of truncated octahedra illustrates how the path-based description extends to decahedral and octahedral clusters (Sections \ref{sec:deca_assembly} and \ref{sec:octa_assembly}). The icosahedral construction also has a documented use in atomistic modeling: it was used to generate starting configurations for the DFT calculations reported by Canestrari et al. \cite{Canestrari2025ncomms}. 

We implement these constructions in  AtomClusterForge (ACF), an open source C++ software tool \cite{AtomClusterForge} for constructing atomic clusters through shell-by-shell architectures and complementary geometric methods. Shells are generated by cutting and folding nets from the relevant two-dimensional lattices, and their assembly is described through paths whose steps depend on the chosen geometry. The construction parameters specify the shell indices, shell type, nearest-neighbor distance, atomic species, and available truncations. This description brings standard reference structures and generalized shell architectures within a common framework, while retaining the geometric differences between the various families. 

Depending on the structural family, the available constructions include chiral and achiral shells, anti-Mackay arrangements, and vertex or edge truncations. Honeycomb shells further connect the approach to fullerene-like architectures. By selecting the shell sequence and assigning species and interatomic distances shell by shell, compact, hollow, and compositionally layered structures can be generated. The output also groups symmetry-equivalent atoms into orbits \cite{Pilati1998symmol,Barcaro2014pccp}, facilitating subsequent chemical decoration while preserving the symmetry of the chosen structure. These features allow the internal organization of a cluster to be specified alongside its overall shape.   

Shell-based constructions are complemented by methods tailored to structures for which a different parametrization is more convenient, e.g. for structures with reduces symmetry. The structures include asymmetric fivefold twins, singly twinned face-centered cubic (FCC) clusters, hexagonal close-packed (HCP) truncated bipyramids, and FCC asymmetric octahedra with independently controlled truncations. 
In the asymmetric fivefold twins, the dimensions of the five sectors can be controlled separately within explicit geometric constraints.  
Additional constructions describe body-centered cubic - face centered cubic (BCC-FCC) core@shell architectures \cite{Langlois2015nl}, of the tetrakis-hexahedral family, on which independent truncations of the BCC core and the FCC pyramids in the shell provide control over the asymmetry of the resulting architecture. 
Finally, the possibility of creating fragments selected from FCC, BCC, and HCP lattices by spherical boundaries or successive neighbor shells is also included. The complementary methods therefore extend the range of accessible geometries beyond the concentric-shell description.     

Existing tools such as the Atomic Simulation Environment \cite{HjorthLarsen2017jpcm} and WulffPack \cite{Rahm2020joss} provide constructors for standard cluster motifs and crystalline particles defined through surface truncations or Wulff constructions. Their documented construction routes, however, do not provide a unified parametrization of chiral and generalized anti-Mackay shells across different polyhedral families, or dedicated constructors for fivefold twins with independently specified sectors and asymmetric BCC@FCC tetrakis-hexahedral architectures. 


The purpose of the present work is to formulate and document these geometric constructions, rather than to determine the equilibrium structure of a particular material. Accordingly, established packing sequences are distinguished from generalized assembly paths whose physical suitability requires further investigation. Geometrically generated configurations provide models for subsequent structural relaxation, energetic comparison, or dynamical studies; their construction alone does not establish their stability. This distinction is particularly important when extending shell assembly to geometries for which the packing rules are not yet fully characterized.   

The paper is organized as follows. Section 2 describes the general settings for generating the structures. Section 3 describes the construction of individual atomic shells and their path-based assembly into multi-shell structures. Section 4 presents the complementary geometric methods, including asymmetric and twinned structures, mixed-lattice core@shell architectures, and lattice fragments. Concluding remarks are given in Section 5. In these sections, we describe both the underlying geometric constructions and their implementation in ACF.

\section{General settings}
Each AtomClusterForge input file begins with three general settings. The \texttt{geometry} setting selects the construction method and determines which structural parameters follow. The \texttt{ordering} and \texttt{output\_formats} settings specify the order of atoms in the output and the formats to be written, respectively. For shell-based constructions, the [shells] section gives the number of shells and defines each shell on a separate line. For the complementary methods, the method-specific input gives the parameters that define the cluster shape. 

The output can generate xyz and pdb files, and also input files for LAMMPS \cite{LAMMPS2022cpc}.
For shell-based methods, a Jmol \cite{Hanson2013jmol} script for showing
   atoms belonging to different orbits can be produced.
The orbits, and the point
group of the cluster, are obtained by a symmetry analysis requested with the
\texttt{sym} output format, which builds on the sets of symmetry-equivalent
atoms of Beruski and Vidal \cite{Beruski2014jcc}. This part of the code was
written with the aid of the large language model Claude (Anthropic), used
through Claude Code, and its results were validated against the
\texttt{PointGroupAnalyzer} of pymatgen \cite{Ong2013pymatgen} and against
SYMMOL \cite{Pilati1998symmol}. The same model was used to consolidate and
optimize the rest of the code, whose construction methods and algorithms
were conceived, conceptualized and designed by the authors. All the code
written or modified with the aid of the model was reviewed, tested and
edited by the authors, who take full responsibility for the code and for
the results reported in this work.

The README file, available together with the software package, lists the accepted values for the settings and provides example input files, together with their output, for all supported geometries.

\section{Construction of atomic shells and path-based assembly of multi-shell structures}\label{sec2}

Icosahedral shells and multi-shell icosahedral aggregates are constructed by the approach of Canestrari et al. \cite{Canestrari2025ncomms}, which generalizes the work of Caspar and Klug \cite{Caspar1962cshs}, originally developed for the structure of viral capsids, and unifies it with the Mackay construction \cite{Mackay1962ac} based on the three-dimensional packing of spheres according to the icosahedral symmetry. 

Here, the same type of approach is generalized to other shapes of aggregates, such as decahedra, FCC octahedra and tetrahedra, and BCC rhombic dodecahedra and cubes. The approach relies on the construction of shells by cutting nets from the plane of the relevant two-dimensional lattice, which is the FCC (111) hexagonal lattice for icosahedra, decahedra, octahedra and tetrahedra, the BCC (110) centered rectangular lattice for rhombic dodecahedra and the BCC (100) square lattice for cubes. The shells are then assembled into three-dimensional compact aggregates by means of path rules  which change according to the geometric structure of the shells. The path rules for icosahedral clusters were established in Ref. \cite{Canestrari2025ncomms} and are resumed in Section \ref{sec:ico_multi}.
For all cluster shapes, the possibility of different truncations of the perfect structures is also included.

In the input file of ACF, a common geometric type must be specified for all shells to be assembled. Then, for each individual shell, one specifies:
\begin{enumerate}[label=\alph*.]
\item The name of the species of the atoms of the shell. Dummy species are also allowed.
\item The distance $\texttt{d}$ between nearest-neighbor atoms in the relevant two-dimensional lattice, which is assumed to be in \AA. If $\texttt{d}$ is not specified, for some predefined elements ACF takes a species default value corresponding to the nearest-neighbor distance in the bulk crystal (with the exception of BCC cubes, see Section \ref{sec:cubes}). Otherwise $\texttt{d}$ must be specified. All positive values of $\texttt{d}$ can be chosen if necessary. 
\item The $h$ and $k$ integer coordinates of the representative point of the shell in the relevant two-dimensional lattice.
\item The type of shell. For shells based on the FCC (111) hexagonal lattice the allowed shell types are \texttt{ck} (standard shells), \texttt{am} (anti-Mackay shells), \texttt{hc} (honeycomb shells). For shells based on the BCC (110) and BCC (100) lattices only \texttt{ck} shells are allowed. 
\item The different truncations of the shell. The possible types of truncations are explained in the following because they depend on the specific geometry and type of shell. 
\end{enumerate}

Table 1 summarizes the planar lattices, shell constructions, truncations, and assembly rules associated with the geometric families considered in this section.

We note that within a given shell, all atoms belong to the same species. However, ACF also generates an output file in which atoms are grouped into orbits (i.e., symmetrically equivalent atoms are grouped into separate lists), making it straightforward to decorate a shell with different species while preserving its overall symmetry.

In principle, ACF can assemble any sequence of shells provided that the shells are listed in the input file in order of increasing radius. Each such sequence defines a path through the corresponding points in the relevant two-dimensional lattice. However, a geometrically constructible sequence may yield a physically unstable structure. Assessing stability requires a model for the interatomic interactions and is beyond the scope of this work.

For icosahedral assemblies, previous work established path rules for physically meaningful sequences involving chiral and achiral shells of different types \cite{Canestrari2025ncomms}, showing that not only the type of sequence is important, but also the size mismatch between atoms in different shells. For the other geometries, we give path rules for standard achiral structures. Generalized assembly rules remain to be established. For decahedra, we propose candidate path rules for generalized sequences that warrant further investigation.
Examples of input files and of their resulting outputs for all types of shells and for various types of multi-shell structures are given together with the software package.

\begin{table}[htp!]
\centering

\caption{Overview of the shell-based constructions implemented in
AtomClusterForge. Assembly entries distinguish standard sequences from
proposed or incompletely characterized paths for generalized shells.
Increments are expressed as $(\Delta h,\Delta k)$; section numbers are
given in parentheses.}
\label{tab:acf-shell-constructions}

\small
\setlength{\tabcolsep}{3pt}
\renewcommand{\arraystretch}{1.12}

\begin{tabularx}{\textwidth}{@{}
  >{\hsize=0.78\hsize\linewidth=\hsize
    \RaggedRight\arraybackslash}X
  >{\hsize=0.82\hsize\linewidth=\hsize
    \RaggedRight\arraybackslash}X
  >{\hsize=1.05\hsize\linewidth=\hsize
    \RaggedRight\arraybackslash}X
  >{\hsize=0.95\hsize\linewidth=\hsize
    \RaggedRight\arraybackslash}X
  >{\hsize=1.40\hsize\linewidth=\hsize
    \RaggedRight\arraybackslash}X
@{}}

\toprule
\textbf{Geometry} &
\textbf{Planar\newline lattice}\tnote{a} &
\textbf{Shell\newline constructions} &
\textbf{Shell \newline truncations} & 
\textbf{Multi-shell assembly} 
\\
\midrule

Icosahedra\par (3.1) &
Hexagonal, \mbox{FCC (111)} &
Mackay, Bergman, chiral; generalized anti-Mackay;
\mbox{honeycomb} &
Removal of atomic rings around vertices.\tnote{b} &
Elementary steps $(1,0)$ or $(0,1)$, including anti-Mackay
transitions, as established in Ref. \cite{Canestrari2025ncomms}. Proposed honeycomb paths connect admissible sites. 
\\
\addlinespace[5pt]

Decahedra\par (3.2) &
Hexagonal, \mbox{FCC (111)} &
Standard achiral, Bergman, chiral; generalized anti-Mackay;
\mbox{honeycomb} &
Apical vertices; Ino and Marks truncations around the
equatorial perimeter.\tnote{b} &
Standard: axis steps of~2, at fixed parity.\par
Generalized: $(2,0)$, $(1,1)$ and $(0,2)$ proposed, including anti-Mackay
transitions. 
\\
\addlinespace[5pt]

Octahedra\par (3.3) &
Hexagonal, \mbox{FCC (111)} &
Standard achiral, Bergman, chiral; generalized anti-Mackay;
\mbox{honeycomb} &
Vertex truncations.\tnote{b} &
Standard: axis steps of~2, at fixed parity.\par
Generalized rules remain to be established. 
\\
\addlinespace[5pt]

Tetrahedra\par (3.4) &
Hexagonal, \mbox{FCC (111)} &
Standard achiral, Bergman, chiral; generalized anti-Mackay;
\mbox{honeycomb} &
Vertex truncations.\tnote{b} &
Standard: axis steps of~4.\par
Generalized rules remain to be established. 
\\
\addlinespace[5pt]

Rhombic dodecahedra\par (3.5) &
Centered rectangular, \mbox{BCC (110)} &
Achiral: $(h,0)$ or $(0,k)$ &
Six $\langle 100 \rangle$ vertices, where four faces meet.&
Unit steps along a coordinate axis. 
\\
\addlinespace[5pt]

Cubes\par (3.6) &
Square, \mbox{BCC (100)} &
Achiral and chiral &
Vertex atoms; single-step edge truncations for
$(h,0)$ or $(0,k)$ shells. &
Standard: unit axis steps.\par
Generalized rules remain to be established. 
\\

\bottomrule
\end{tabularx}

\begin{tablenotes}[flushleft]
\footnotesize

\item[a]
For honeycomb shells, the hexagonal lattice is replaced by its
honeycomb derivative. Icosahedral honeycomb indices satisfy
$|h-k|\equiv 0\pmod{3}$.

\item[b]
No truncations are allowed for honeycomb shells in these
geometric families.

\item[]
\textit{Special cases.}
Ino decahedra  and cuboctahedra use the dedicated shell constructions of
Sections~3.2.4 and 3.3.4.
\end{tablenotes}
\end{table}

\subsection{Icosahedra}

\subsubsection{Mackay and chiral shells}
\begin{figure}[h!]
    \centering
    \includegraphics[width=1\linewidth]{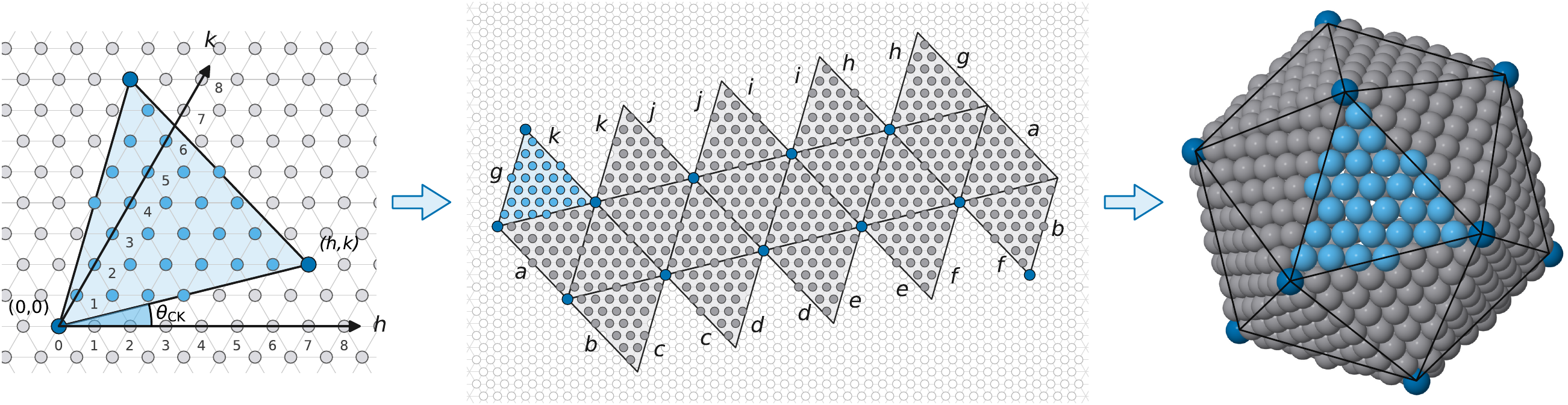}
    \caption{An icosahedral shell is obtained by cutting and folding a net of 20 equilateral triangles from the close-packed plane \cite{Caspar1962cshs,Canestrari2025ncomms}. The first triangle (left panel) is constructed by drawing one side from the lattice origin to a point $(h,k)$ and completing it with the other two sides. The triangle is then repeated 20 times to form the net (central panel). Pairs of boundary segments labelled with the same letter are joined upon folding, forming the edges of the three-dimensional shell (right panel). Thus, the point $(h,k)$ is sufficient to fully specify the geometry of the icosahedral shell, with $(h,k)=(6,2)$ in the example shown. The shell $(0,0)$ consists of a single atom.}
    \label{fig:ico_construction}
\end{figure}

\begin{figure}[h!]
    \centering
    \includegraphics[width=1.\linewidth]{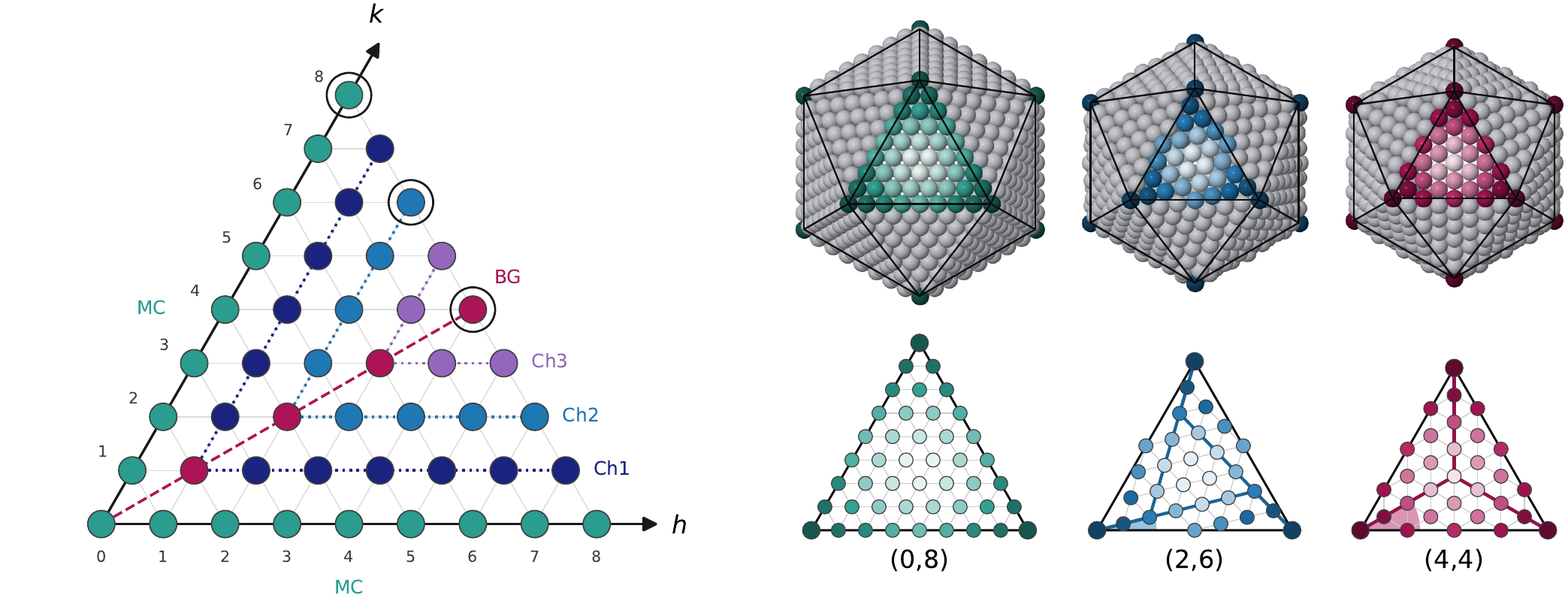}
    \caption{Examples of various shells obtained from different $(h,k)$ pairs. In the left panel, the colors indicate different chirality classes \cite{Canestrari2025ncomms} Ch$n$, $n=0,1,\dots$, with $n=0$ (points on the coordinate axes) giving the Mackay shells (MC), belonging to the CH$0$ class, whereas points on the bisector, which are at the starting point of chirality classes, represent Bergman shells (BG) \cite{Bergman1957ac}. While Mackay and Bergman shells are achiral, all other shells are chiral, with enantiomers corresponding to points symmetrically placed with respect to the bisector. The shells corresponding to the encircled points of the left panel ((0,8),(2,6),(4,4)) are shown in the right panel.}
    \label{fig:ico_index}
\end{figure}

Close-packed achiral and chiral shells are constructed according to the procedure explained in Fig. \ref{fig:ico_construction} \cite{Canestrari2025ncomms}. In ACF, these shells are labeled as \texttt{ck} shells, and they are constructed by specifying the coordinates $(h,k)$ of points in the hexagonal lattice (see Fig. \ref{fig:ico_construction}), where the axes are chosen to form an angle of $\pi/3$. 
 Fig. \ref{fig:ico_index} shows different types of shells, and their classification into chirality classes \cite{Canestrari2025ncomms}.  Chirality class Ch$n$, $n\geq0$, begins at point $(n,n)$ and then includes the points 
$(n,n+p)$ and $(n+q,n)$, with $p,q>0$. 

For $(h,k) \neq (0,0)$, defining the triangulation number $T$ as
\begin{equation}
    T=h^2+k^2+hk
    \label{eq:t}
\end{equation}
the total number of atoms in the shell is given by
\begin{equation}
    n_{at} = \frac{n_f}{2} T +2,
    \label{eq:ico_atom_shell}
\end{equation}
where $n_f=20$ is the number of facets in the icosahedron.
Shell (0,0) contains one atom.

\subsubsection{Generalized anti-Mackay shells}
\begin{figure}[h!]
    \centering
    \includegraphics[width=1\linewidth]{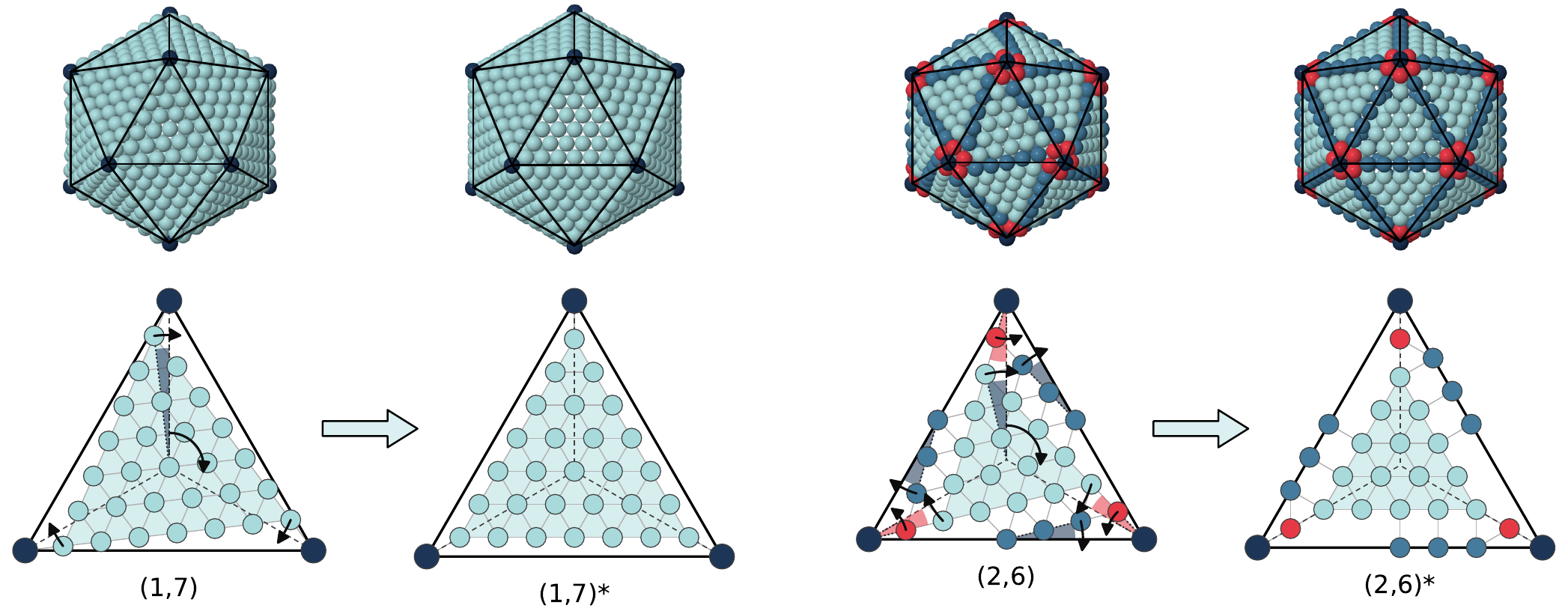}
    \caption{Correspondence between chiral shells and anti-Mackay shells \cite{Canestrari2025ncomms}. The anti-Mackay shell corresponding to $(h,k)$ is indicated by $(h,k)^*$. Anti-Mackay shells are achiral; therefore two chiral enantiomeric shells correspond to the same anti-Mackay shell. }
    \label{fig:ico_am_transform}
\end{figure}

Anti-Mackay shells are achiral; however, as demonstrated in Ref. \cite{Canestrari2025ncomms}, they can be put in correspondence with chiral shells (Fig. \ref{fig:ico_am_transform}), because they contain the same number of atoms and can be transformed into one another via collective rotations of atom patches. In ACF, anti-Mackay shells are labeled as \texttt{am} shells and they are specified by the same $h$ and $k$ the corresponding chiral shells. In order to distinguish them from chiral shell, \texttt{am} shells are labeled by $(h,k)^*$. Two enantiomeric \texttt{ck} shells correspond to the same \texttt{am} shell. Bergman shells are common to both \textbf{ck} and \texttt{am} constructions.

Rather than being a mere mathematical curiosity, anti-Mackay shells are observed across a wide variety of systems, both experimentally and in computer simulations. Anti-Mackay arrangements of the class Ch1 were experimentally found in the outer shells of argon clusters \cite{Northby1984prl}. Nanoalloys with external Ch1 anti-Mackay shells were found in simulations of core@shell Cu@Ag, Ni@Ag, Co@Ag and Ni@Au clusters \cite{Rossi2004prl,Bochicchio2010nl}.  Aggregates of colloidal particles presenting generalized anti-Mackay shells were found in several experiments and simulations \cite{deNijs2015natphys,Wang2018ncomms,Wang2019acsnano,Chen2021natphys,Lee2022ncomms}.

\subsubsection{Honeycomb shells}

\begin{figure}[h!]
    \centering
    \includegraphics[width=1\linewidth]{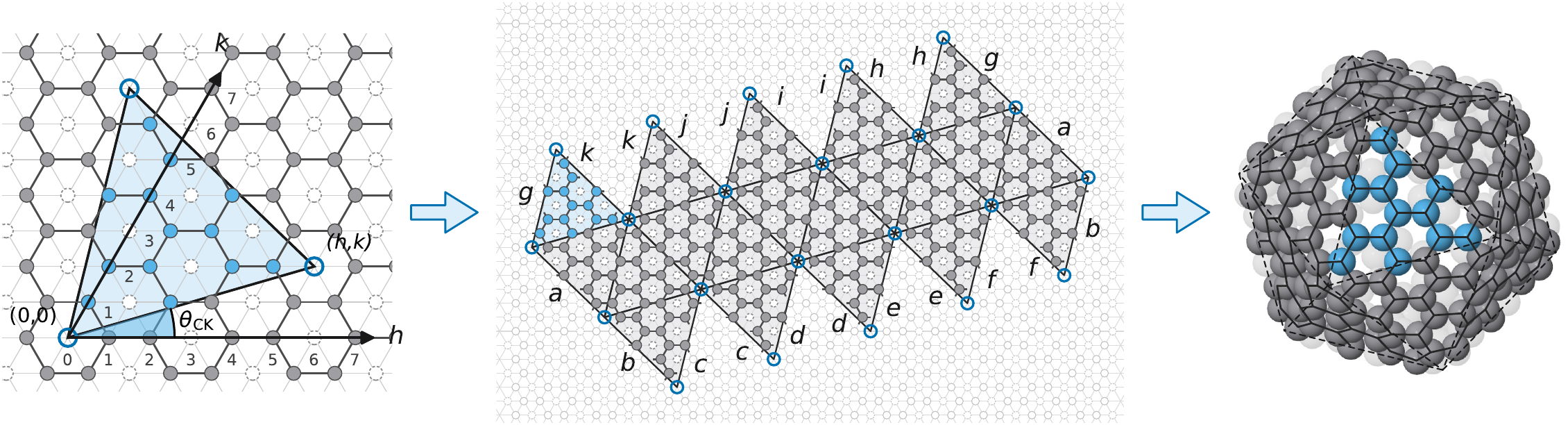}
    \caption{Construction of a shell starting from the two-dimensional honeycomb lattice.}
    \label{fig:hc_ck_shell}
\end{figure}

The two-dimensional honeycomb lattice, i.e. the lattice of graphene and silicene, is obtained from the hexagonal lattice by removing points at the center of each hexagon, as in Fig. \ref{fig:hc_ck_shell}. Shells with icosahedral symmetry can be obtained in an analogous way to those of the hexagonal lattice. This procedure also allows for the construction of chiral and Bergman-type shells, i.e. the different types of icosahedral fullerenes \cite{Fowler1995atlas}. There is a constraint in the construction of these shells, because the point $(h,k)$ must correspond to a hole in the lattice, which implies that $|h-k|$ must be a multiple of 3. The shell (3,0) (or (0,3)) gives the structure of the C$_{60}$ fullerene \cite{Kroto1985nature}.  In ACF, honeycomb shells are labeled as \texttt{hc}. 
The number of atoms in a shell is
\begin{equation}
    n_{at} = \frac{20}{3} T
\end{equation}

\subsubsection{Vertex-truncated shells}
\begin{figure}
\includegraphics[width=1.\linewidth]{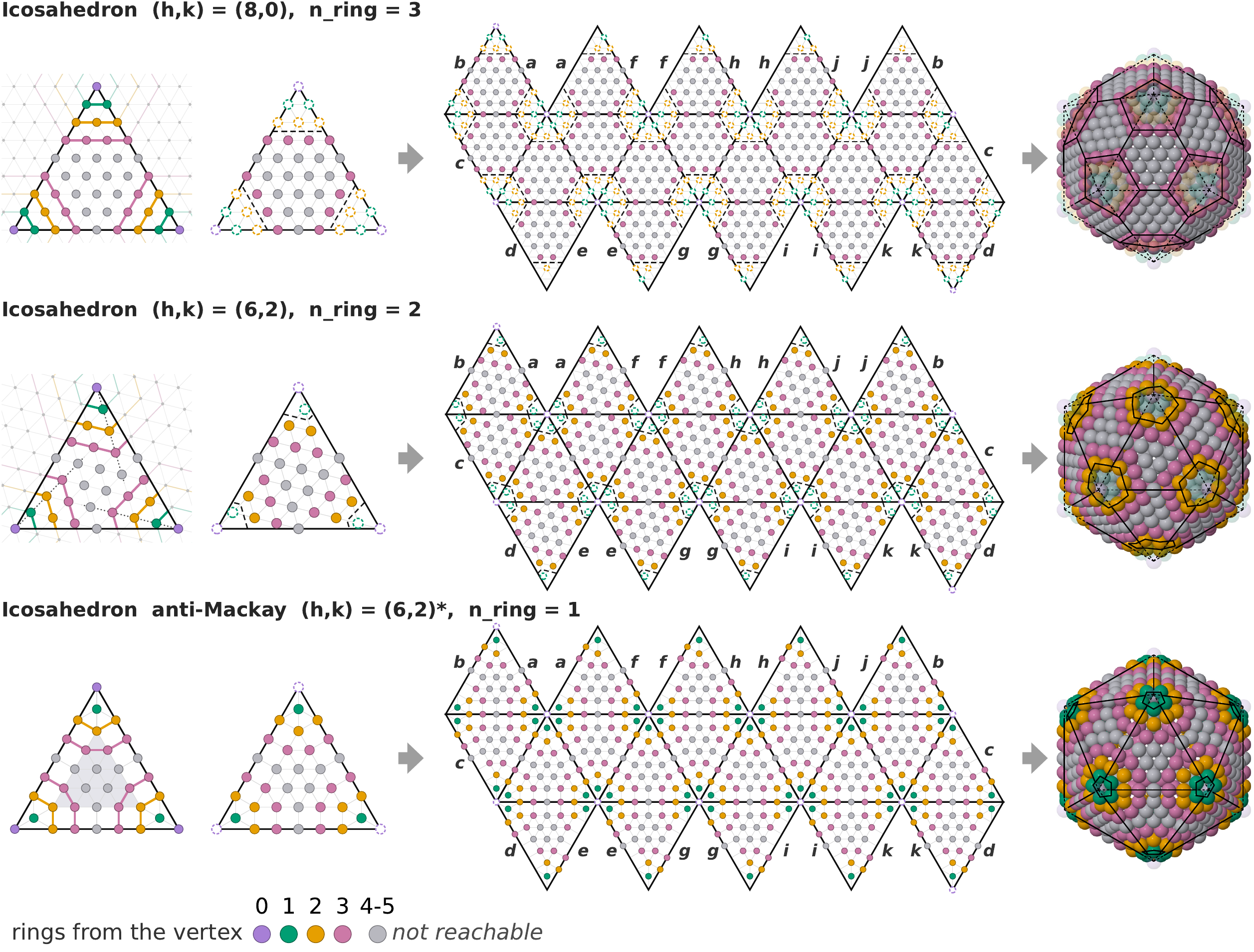}
\caption{Vertex truncations are shown for atomic segments that form a fivefold ring, for different types of icosahedral shells. In each row, the left panel shows a complete facet of the icosahedron, the second panel shows the atoms to be eliminated (those represented by empty circles), the third panel shows the resulting net in the close-packed plane and the fourth panel gives the shell after folding the net.}
\label{fig:ico_rings}
\end{figure}

Truncations around the vertices of an icosahedral shell can be made by progressively removing atomic rings. For $\texttt{n\_ring}=0$ no truncation is made, whereas $\texttt{n\_ring}=1$ eliminates the vertex atom only. For $\texttt{n\_ring}> 1$, further atomic rings are removed around the vertices. 
The constraint on $\texttt{n\_ring}$ is
\begin{equation}
    \texttt{n\_ring} \leq \left\lfloor \frac{h+k}{2} \right\rfloor,
\end{equation}
i.e. it must not exceed half the lattice steps that are necessary to connect two neighbor icosahedral vertices.
Fig. \ref{fig:ico_rings} shows how this procedure is applied to examples of Mackay, chiral and anti-Mackay shells. No truncations are allowed for honeycomb shells.

\subsubsection{Assembly of multi-shell icosahedra}

\begin{figure}
    \centering
    \includegraphics[width=0.5\linewidth]{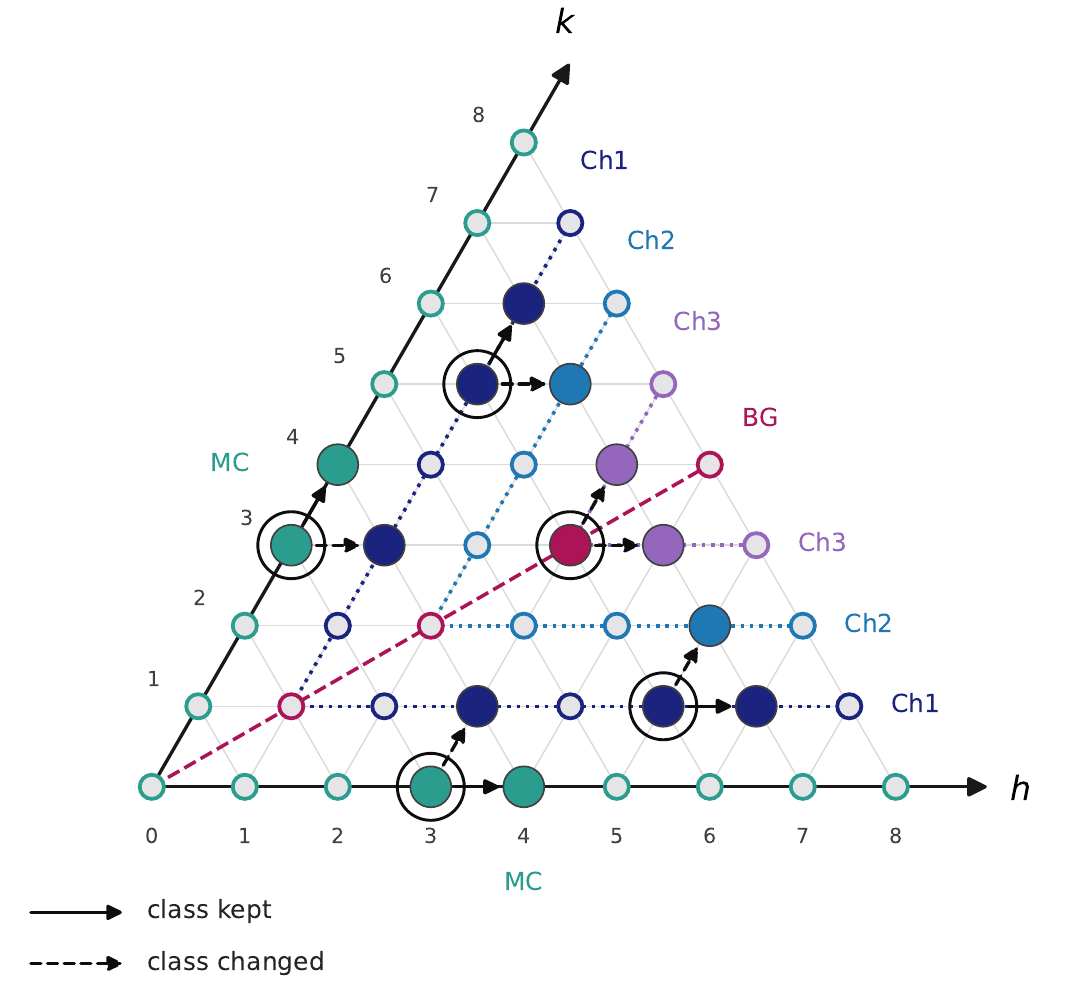}
    \caption{Elementary steps in the two-dimensional hexagonal lattice to assemble consecutive concentric icosahedral shells \cite{Canestrari2025ncomms}. These steps are of the types $(h,k)\to (h,k+1)$ or $(h,k)\to (h+1,k)$. In the upper sector of the bisected angle, the step $(h,k)\to (h,k+1)$ preserves the chirality class, while $(h,k)\to (h+1,k)$ increments the chirality class by one. The opposite holds for the lower sector.}
    \label{fig:ico_steps}
\end{figure}

The assembly of multishell icosahedra made of close-packed and anti-Mackay shells is obtained by drawing paths in the hexagonal lattice, whose elementary steps are shown in Fig. \ref{fig:ico_steps} \cite{Canestrari2025ncomms}. These steps go from a lattice point to one of its first neighbors along one of the coordinate lattices, incrementing either $h$ or $k$ by 1. Other types of steps, eg. those to other first neighbors or to more distant neighbors, are  possible, but they are less likely to produce physically meaningful structures \cite{Canestrari2025ncomms}. Steps involving the assembly of anti-Mackay shells are also possible, for example $(h,k)\to (h,k+1)^*$, $(h,k)^*\to (h,k+1)^*$ and $(h,k)^*\to (h,k+1)$ steps. We note in passing that the atoms of an anti-Mackay shell grown on top of a Mackay shell occupy pseudo-HCP rather than pseudo-FCC sites.

As shown in Ref. \cite{Canestrari2025ncomms}, physically meaningful assembly needs lattice mismatch between the atoms in the different shells, with the more external shell being made of larger and larger atoms for optimal assembly.  We note that multi-shell hollow structures can be constructed by starting the path from a point $(h,k)\neq (0,0)$.

For honeycomb shells, onion-like structures can be constructed via a path procedure in which each step connects allowed sites—that is, both the starting and arrival sites must have \(\vert{}h-k\vert{}\) as a multiple of 3. Furthermore, honeycomb shells can be layered onto other types of icosahedral shells, and vice versa.

\begin{figure}[h!]
    \centering
    \includegraphics[width=1\linewidth]{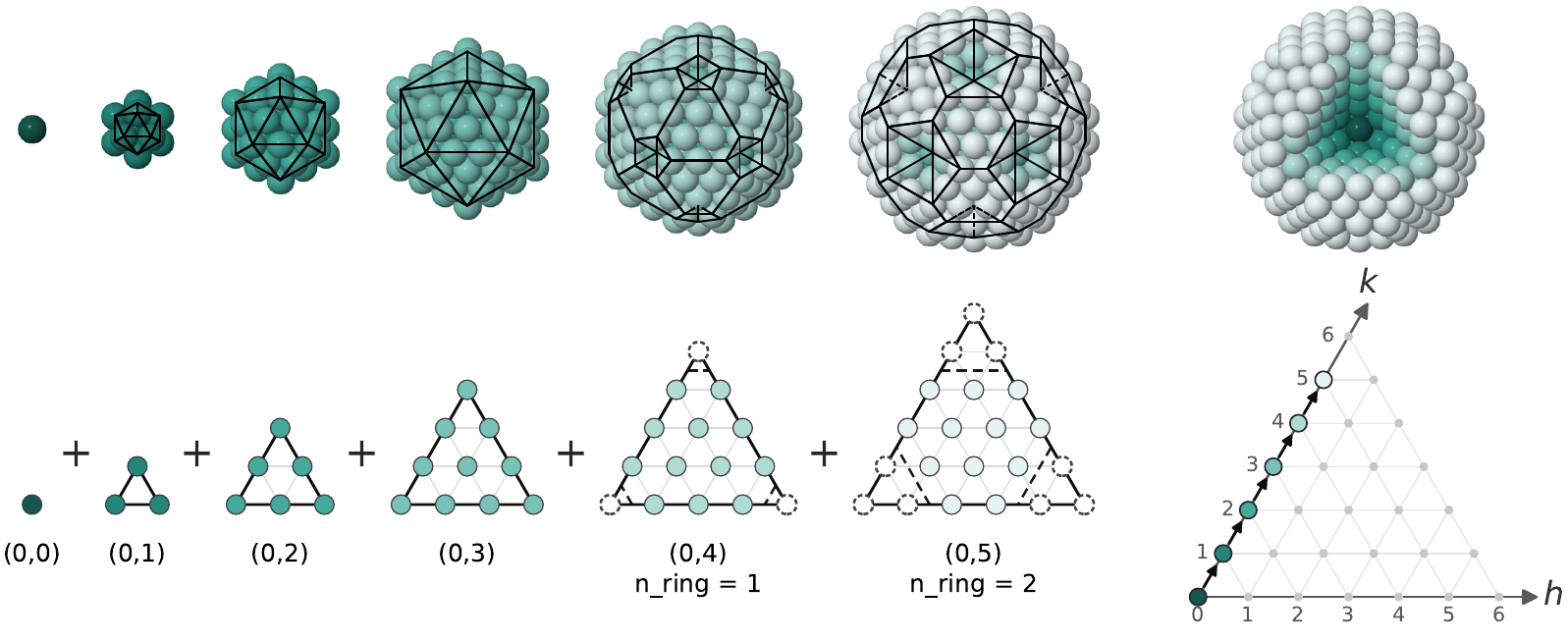}
    \caption{Vertex-truncated shells are assembled to obtain a Chui icosahedron \cite{Chui2007prb,Barnard2008jpcc}, which is a Mackay icosahedron with vertex reconstruction in the form of \textit{fivefold rosettes}. If the outermost shell, say shell $p$, is truncated with a given $\texttt{n\_rings}=q$, shell $p-1$ must be truncated by $q-1$ and so on, to reach shell $p-q$ where $q=0$ and no truncation is made.}
    \label{fig:ico_mackay_vtrunc}
\end{figure}

Multi-shell icosahedra with vertex truncations can be obtained as shown in Fig. \ref{fig:ico_mackay_vtrunc}.
Mackay icosahedra with these truncations were theoretically predicted in molecular-dynamics simulations of gold clusters by Chui et al. \cite{Chui2007prb,Barnard2008jpcc}. 
In ACF, the truncation of vertices is generalized to all icosahedra that can be constructed by assembling the various types of shells described in the previous sections.

The icosahedral construction described here was used to generate starting configurations for the DFT calculations reported by Canestrari et al. \cite{Canestrari2025ncomms}. As a reproducible example, we provide the AtomClusterForge input and reference coordinates for the Na$_{13}$@K$_{32}$ cluster, and the resulting coordinates after local relaxation by DFT \cite{AtomClusterForge}.

\label{sec:ico_multi}

\subsection{Decahedra}\label{sec3}

\subsubsection{Complete chiral, achiral and anti-Mackay shells}

\begin{figure}[h!]
    \centering
    \includegraphics[width=1\linewidth]{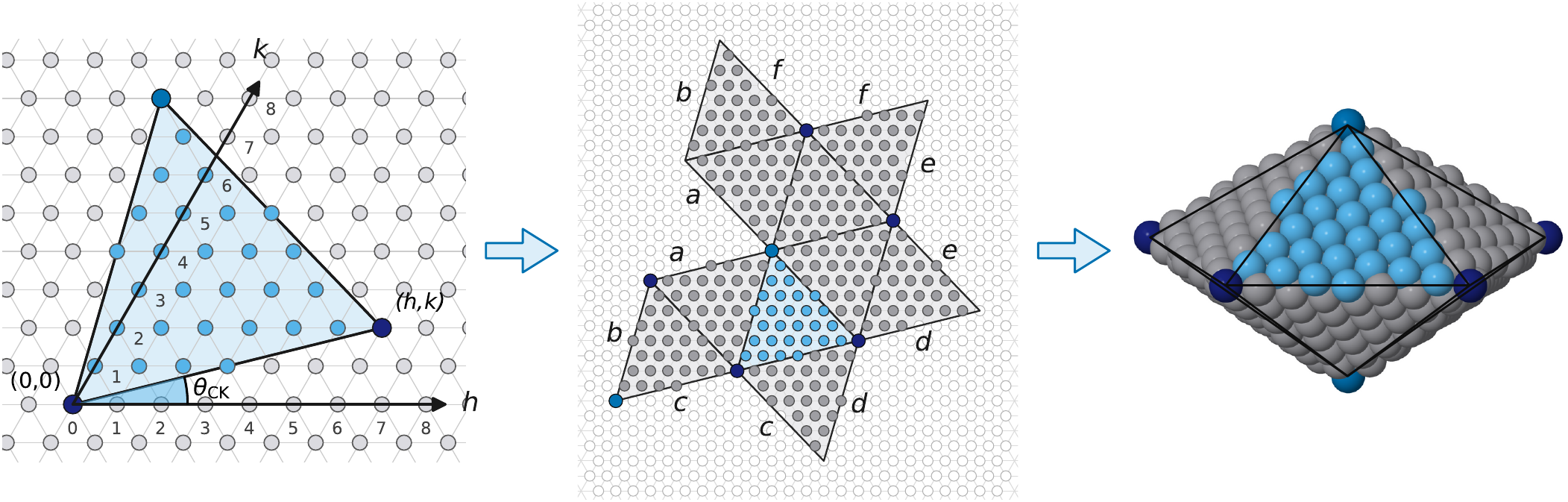}
    \caption{A decahedral shell is obtained cutting and folding a net made of 10 equilateral triangles in the close-packed plane. The first triangle is built in the same way as in icosahedral shells, i.e. by drawing one side from the origin of the lattice to a point $(h,k)$ and completing it with the other two sides. The triangle is then repeated 10 times to form the net, so that the point $(h,k)$ is sufficient to fully specify the decahedral shell. The shell (0,0) contains only one atom. The shell in the figure is chiral of class Ch2 ($(h,k)=(6,2)$).}
    \label{fig:deca_ck_shell}
\end{figure}

Decahedral shells are obtained by folding the net of Fig. \ref{fig:deca_ck_shell}, which contains 10 equilateral triangles. The result is a pentagonal bipyramid with a fivefold symmetry axis passing through the top and bottom (apical) vertices ($z$ direction), and a pentagonal perimeter around the common base of the two pyramids. The five equatorial vertices along the perimeter are symmetry-equivalent to each other, but are inequivalent to the two axial vertices.
For $(h,k) \neq (0,0)$, the number of atoms in the shell is given by Eq. (\ref{eq:ico_atom_shell}) with $n_f=10$.
Shell (0,0) contains one atom. 

\begin{figure}
    \centering
    \includegraphics[width=1\linewidth]{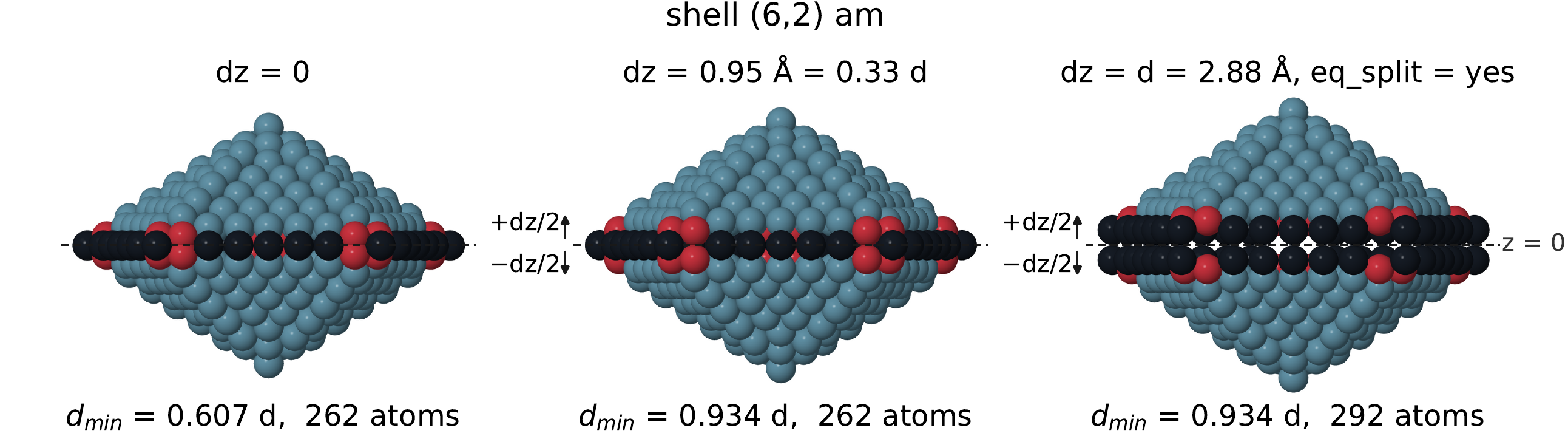}
    \caption{Effect of \texttt{dz} on a decahedral shell. Left panel: the shell with $\texttt{dz}=0$. The shell is made of Au atoms, with $d=2.88$ \AA.  Middle panel: a non-zero $dz$ is applied, with $\texttt{eq\_split} = \texttt{no}$. Right panel; $dz>0$ but with $\texttt{eq\_split} = \texttt{yes}$.  }
    \label{fig:deca_dz_62am}
\end{figure}

Besides the standard achiral shells corresponding to \((h,0)\) or \((0,k)\), chiral, Bergman-type and anti-Mackay shells can be constructed in the same way as icosahedral ones once the lattice point \((h,k)\) is specified, and grouped into chirality classes Ch$n$. However, it should be noted that in these shells, atomic overlap at the perimeter can introduce geometric frustration, due to the sharp angle between the upper and the bottom caps of the shell. In order to mitigate atomic overlap the parameter \texttt{dz} can be set: atoms with $z>0$ and with $z<0$ are vertically displaced by $\texttt{dz}/2$ and $-\texttt{dz}/2$, respectively (see Fig. \ref{fig:deca_dz_62am}). For atoms on the equatorial plane, i.e. with $z=0$, there are two options: for \texttt{eq\_split=no} each atom is left at its position; for \texttt{eq\_split=yes}, two copies of each atom are made, ad displaced by  $\pm\texttt{dz}/2$.

Honeycomb shells are also possible for decahedra. No truncations are allowed for these shells. 

\subsubsection{Shells with Ino, Marks and vertex truncations}

\begin{figure}
    \centering
    \includegraphics[width=1\linewidth]{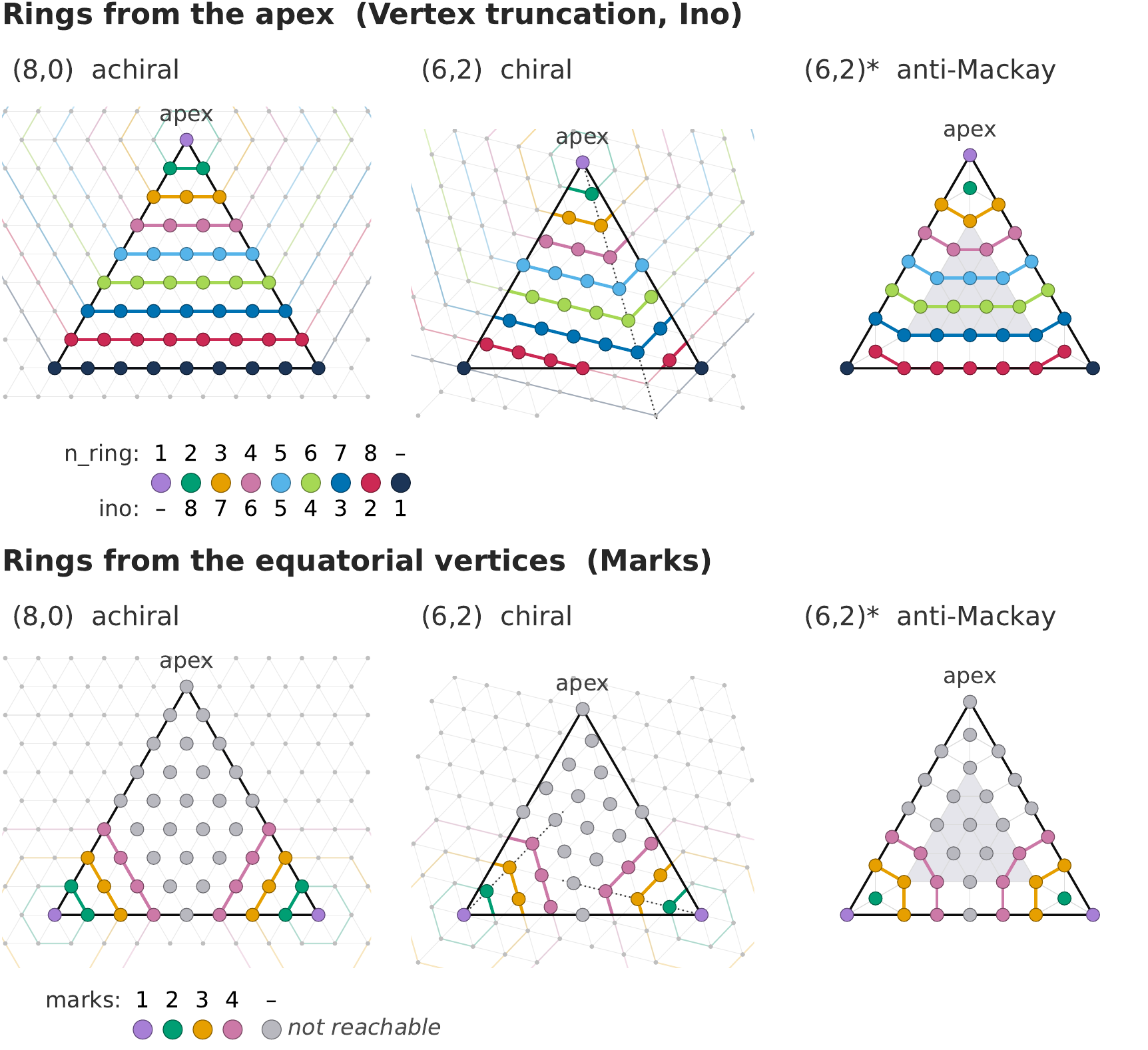}
    \caption{Truncations of a decahedral shell. For apical and Ino truncations, the shell is subdivided into rings whose numbering start from the apex. Then, the rings are sequentially removed from the top for apex truncations, and from the bottom for Ino truncations (see the top row in the figure). For Marks truncations, each triangle in the shell is subdivided into rings starting at the equatorial vertices (bottom row). The rings are sequentially removed from each equatorial vertex.}
    \label{fig:ring_lattice_deca}
\end{figure}

\begin{figure}
    \centering
    \includegraphics[width=1\linewidth]{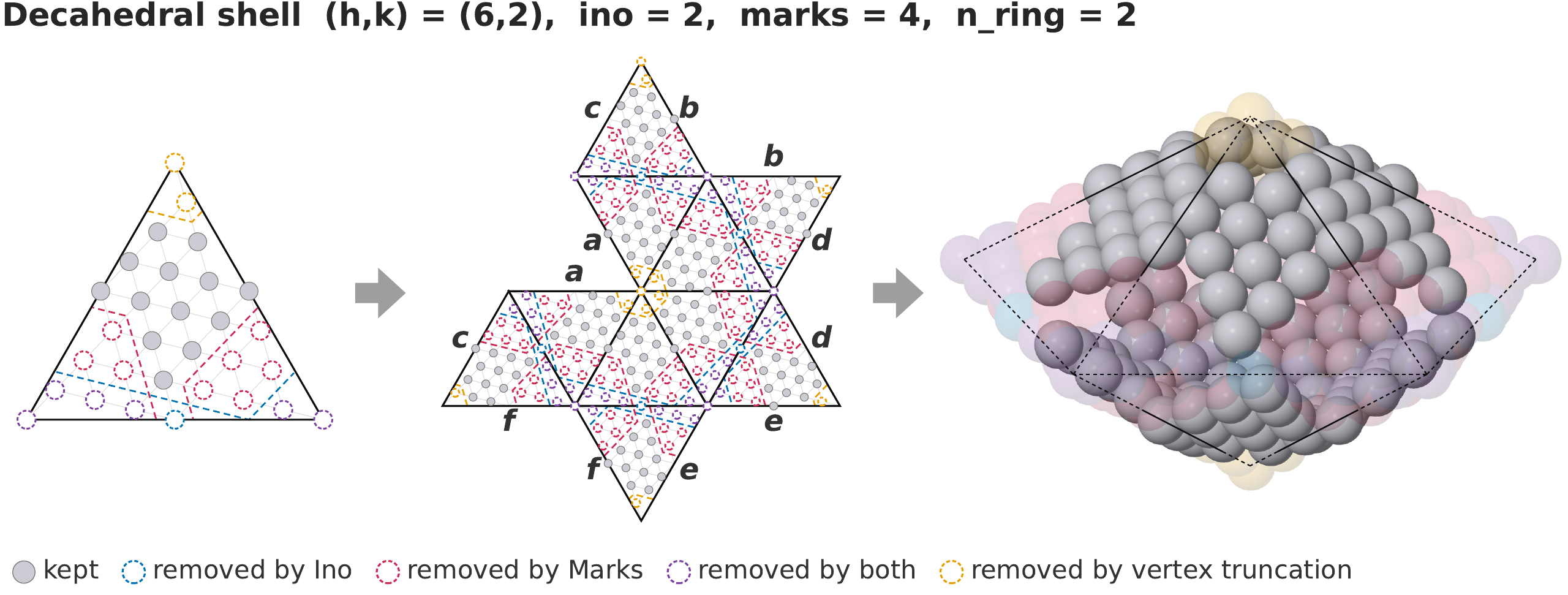}
    \caption{Example of truncations of a decahedral shell.}
    \label{fig:placeholder}
\end{figure}

The possible truncations are explained in Fig. \ref{fig:ring_lattice_deca}.  Truncations are made at apical vertices by setting the variable \texttt{n\_ring} in the same way as in the icosahedral shells. Truncations around the pentagonal perimeter can be of Ino \cite{Ino1969} and Marks \cite{Marks1984,Marks1994rpp} types, and are specified by the \texttt{n\_ino} and \texttt{n\_marks} variables. All these variables take integer values $\geq 0$; in addition they obey to the following constraints
\begin{subequations}
\label{eq:constraints_dh_shell} 
\begin{eqnarray}
\texttt{n\_ring} +  \texttt{n\_ino} & \leq &h+k  \\ 
\texttt{n\_ring} +  \texttt{n\_marks} &\leq& h+k \\  
\texttt{n\_marks} &\leq& \left\lfloor \frac{h+k}{2} \right\rfloor.\ 
\end{eqnarray}
\end{subequations}
An example of truncations in a decahedral shell is given in Fig. \ref{fig:placeholder}.

\subsubsection{Assembly of multi-shell decahedra}
\label{sec:deca_assembly}

\begin{figure} [h!]
\includegraphics[width=\linewidth]{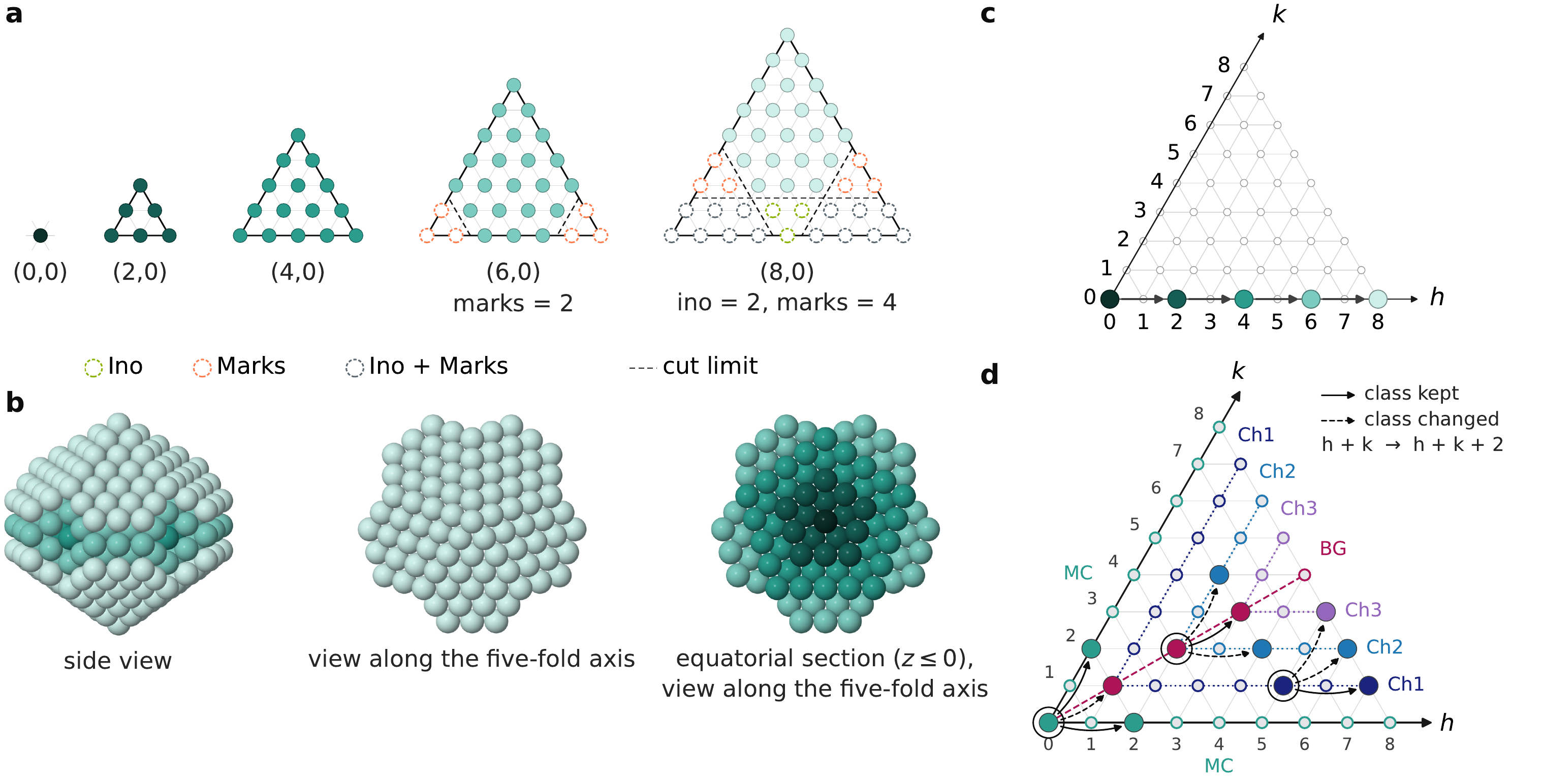}
\caption{(a-c) An example of a decahedron obtained by assembling shells. The path in the close-packed plane for this achiral decahedron is along a coordinate axis: $(0,0) \to (2,0) \to (4,0) \to (6,0) \to (8,0)$. The shells (6,0) and (8,0) are truncated to obtain the Marks truncated decahedron \cite{Marks1994rpp,Baletto2005rmp} with 434 atoms. (d) Suggested elementary steps for assembling decahedral shells: $(h,k)\to (h,k+2)$, $(h,k) \to (h+2,k)$, $(h,k) \to (h+1,k+1)$.}
\label{fig:marks_deca_shells}
\end{figure}

Standard achiral decahedra \cite{Baletto2005rmp} can be divided into two classes depending on the parity of \texttt{n\_ax}: structures with an odd \texttt{n\_ax} feature a central atom, whereas those with an even \texttt{n\_ax} do not. The construction paths for these decahedra run along one of the coordinate axes in steps of two units (see Fig. \ref{fig:marks_deca_shells}(a,c)), starting from (0,0) for odd \(\texttt{n\_ax}\) and from (1,0) or (0,1) for even \(\texttt{n\_ax}\). 

Beyond standard achiral structures, chiral and/or anti-Mackay shells can also be assembled. Although their path rules are not yet as well established as in the icosahedral case \cite{Canestrari2025ncomms}, it is reasonable to propose generic forward steps of two units, as illustrated in Fig.~\ref{fig:marks_deca_shells}(d). These steps can be also of the type $(h,k) \to (h+1,k+1)$. For example, a path like
$(0,0) \to (0,2) \to (0,4) \to (1,5)$ generates an outer chiral shell on top of a standard decahedron, or a anti-Mackay outer shell if the last step goes to $(1,5)^*$. Decahedra with anti-Mackay shells of this type were observed in simulations of the growth of Ag clusters \cite{Baletto2001ss}. As in the icosahedral case, lattice mismatch is likely to be beneficial when assembling shells of different chirality classes. Work is in progress on this point.

For $h>k+1$, the moves
$(h,k)\to(h,k+1)$ and $(h,k)\to(h+1,k+1)$ lead to two shells in the next
chirality class, separated by one step within that class. As discussed in
Appendix~\ref{app:deca}, they can be brought into
approximate coincidence by displacing the upper and
lower caps of the smaller shell in opposite directions
along $z$, rotating that shell about the fivefold axis,
and applying suitable truncations to both shells.

\subsubsection{Assembly of Ino decahedra}
A standard Ino decahedron \cite{Ino1969} is obtained by truncating a decahedron around the basal perimeter. The depth of the truncation is chosen in such a way that five square \(\{100\}\)-like facets are finally exposed. Within the decahedral family, Marks decahedra are generally energetically favored over Ino decahedra because further truncation creates re-entrant \(\{111\}\) facets \cite{Baletto2002jcp,Baletto2005rmp}. This Ino series shares the same sequence of geometric magic numbers as Mackay icosahedra and cuboctahedra (\(N=13,55,147,309,561,\ldots\)), allowing the three motifs to be compared at fixed atom count. 

Ino decahedra are assembled shell by shell. The shells are numbered by the integer $h$, while $k$ must be set to zero.

\subsection{FCC octahedra}

\subsubsection{Complete chiral, achiral and anti-Mackay shells}

\begin{figure}[h!]
    \centering
\includegraphics[width=1\linewidth]{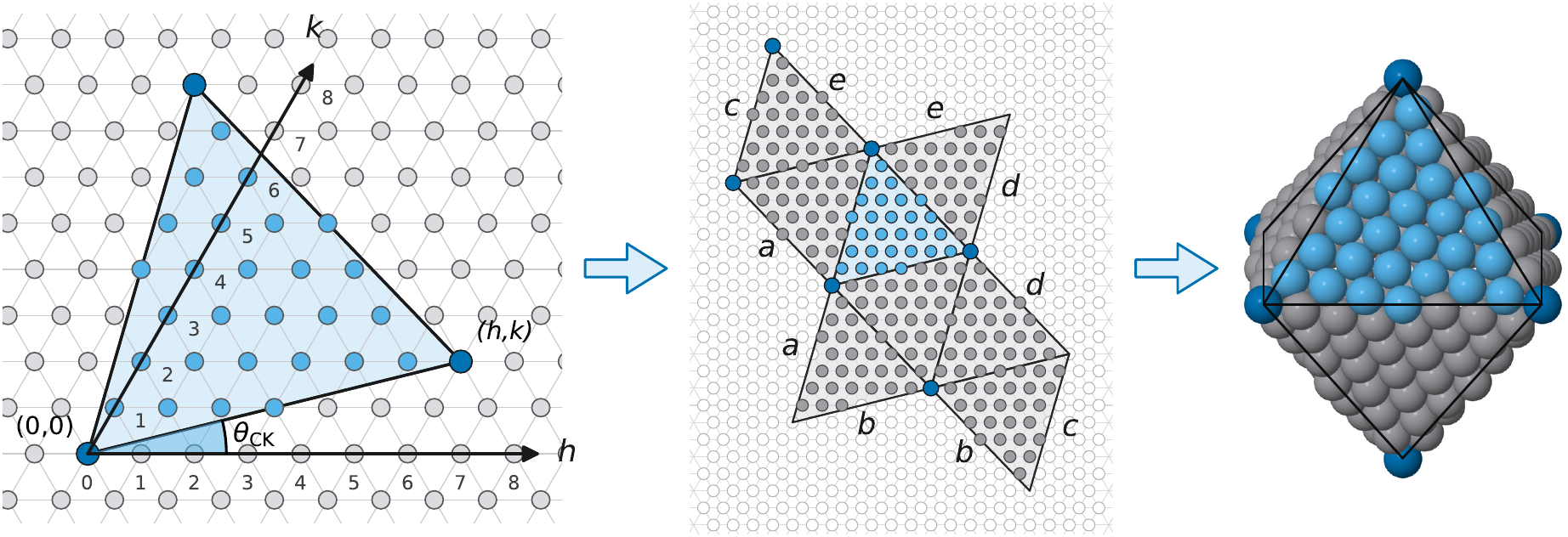}
    \caption{An octahedral shell is obtained cutting and folding a net made of 8 equilateral triangles in the close-packed plane. The first triangle is built in the same way as in icosahedral shells, i.e. by drawing one side from the origin of the lattice to a point $(h,k)$ and completing it with the other two sides. The triangle is then repeated 8 times to form the net, so that the point $(h,k)$ is sufficient to fully specify the octahedral shell. The shell in the figure is chiral of class Ch2 ($(h,k)=(6,2)$).}
    \label{fig:octa_ck_shell}
\end{figure}

Octahedral shells are obtained by folding the net of Fig. \ref{fig:octa_ck_shell}, which contains 8 equilateral triangles. The result is a square bipyramid with six equivalent vertices. For $(h,k) \neq (0,0)$, the number of atoms in the shell is given by Eq. (\ref{eq:ico_atom_shell}) with $n_f=8$. Chiral and anti-Mackay shells can be constructed too, in the same way as in the previous cases, and chirality classes Ch$n$ can be defined. 

Besides the standard achiral shells, corresponding to \((h,0)\) or \((0,k)\), chiral, Bergman-type and anti-Mackay shells can be constructed  once the lattice point \((h,k)\) is specified, in the same way as icosahedral and decahedral ones. 
Honeycomb shells are also possible.

\subsubsection{Shells with truncations}
\label{sec:octa_trunc}

Vertex truncations are possible also for octahedral shells by setting the variable $\texttt{n\_ring>0}$, as shown in Fig. \ref{fig:oct_packing}(a).  No truncations are allowed for honeycomb shells.

\subsubsection{Assembly of multi-shell octahedra}
\label{sec:octa_assembly}
\begin{figure}
    \centering
    \includegraphics[width=1\linewidth]{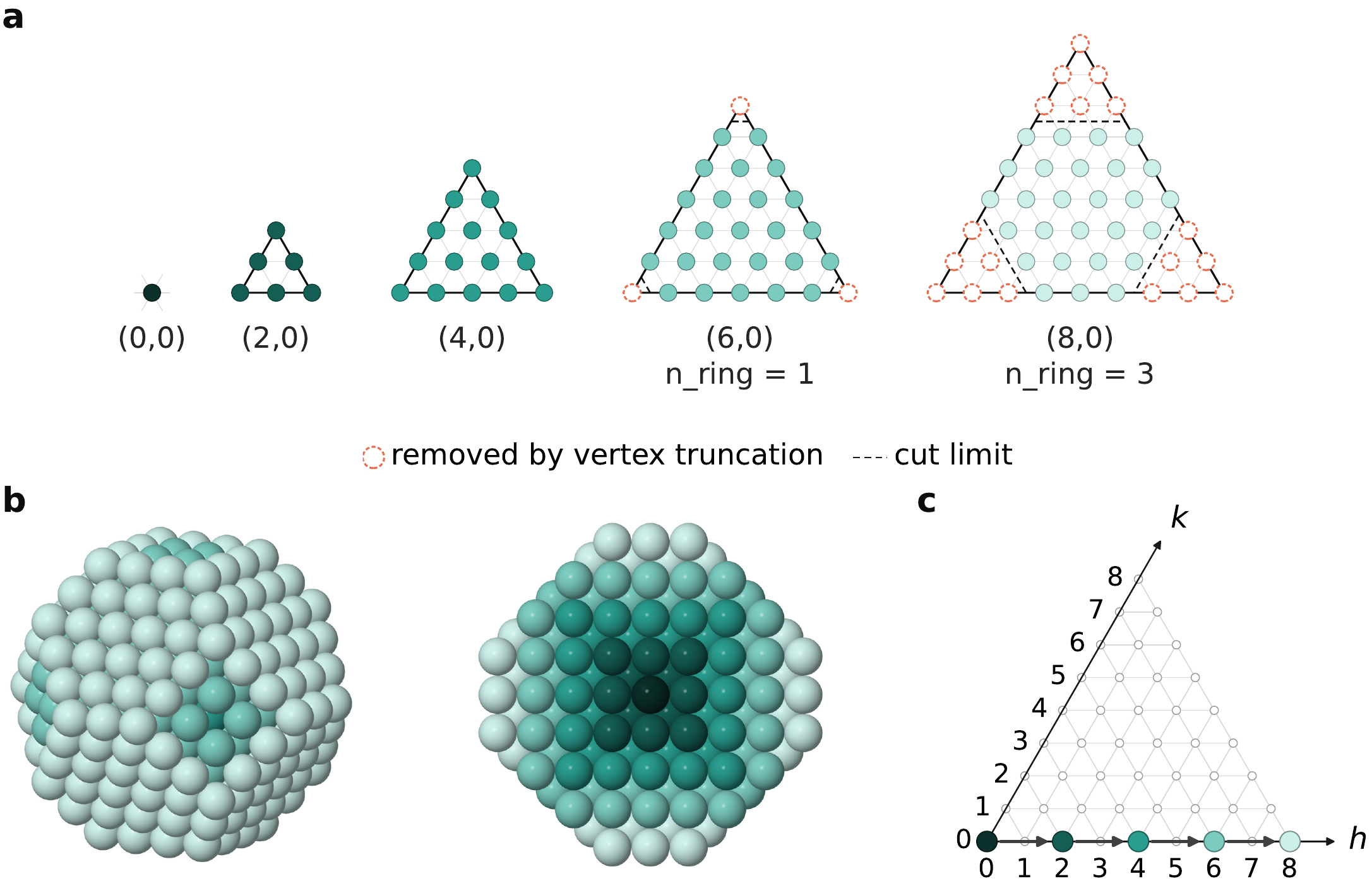}
    \caption{(a) Octahedral shells with vertex truncations. (b) The shells are assembled into a truncated octahedron.}
    \label{fig:oct_packing}
\end{figure}

Standard achiral octahedra and truncated octahedra can be constructed
using paths that run along the coordinate axes, as illustrated in
Fig.~\ref{fig:oct_packing}(b). As with decahedra, octahedra fall into
two classes according to the parity of \texttt{n\_ax}. In a sequence
of fixed parity, atoms in shells of the opposite parity occupy
octahedral interstitial sites. If the outermost shell has the
opposite parity, its atoms occupy HCP adsorption sites. If all atoms in the cluster are of the same type, however, the atoms in the outermost shell at HCP adsorption sites lie too close to the underlying surface. A larger value of \texttt{d} for this shell (i.e. lattice mismatch) may therefore improve the structural stability of the cluster \cite{Settem2022am}.

Chiral, Bergman, and anti-Mackay shells can also be assembled. The assembly rules for these shells remain to be established. Limiting increments in \(h\) or \(k\) to at most two units is likely to yield most of the physically meaningful structures. However, a step of the form \((h,0) \to (h+1,1)\) places the outer-shell atoms at on-top sites, where each atom has one nearest neighbor in the underlying shell. When assembling decahedral shells in the same way, the corresponding sites are threefold, of HCP type.

\subsubsection{Assembly of cuboctahedra}
The cuboctahedron is a special member of the family of truncated octahedra, in which the eight hexagonal \(\{111\}\) facets become equilateral triangles and the six \(\{100\}\) facets remain square. In the classical Wulff construction, the distance from the crystal center to each facet is proportional to its surface energy $\gamma$ \cite{Wulff1901,Baletto2005rmp,Ringe2013jpcc}. An ideal cuboctahedral Wulff shape therefore requires \(\gamma_{\{100\}}/\gamma_{\{111\}}=\sqrt{3}/2\approx 0.866\), whereas most FCC metals have \(\gamma_{\{100\}}>\gamma_{\{111\}}\). Some calculations for FCC strontium predict the reverse ordering, but the ratio reported by Vitos et al. is about \(0.95\) \cite{Vitos1998ss}, thus rather far from the value required for an ideal cuboctahedron. Nevertheless, as in the case of Ino decahedra, cuboctahedra are often used as reference structures in computational studies because they share the same sequence of geometric magic numbers as Mackay icosahedra. Cuboctahedra are assembled shell by shell of the type $(h,0)$. Vertex truncations are allowed but only for $\texttt{n\_ring}=0,1$.

\subsection{FCC tetrahedra}

\begin{figure}[h!]
    \centering
\includegraphics[width=1\linewidth]{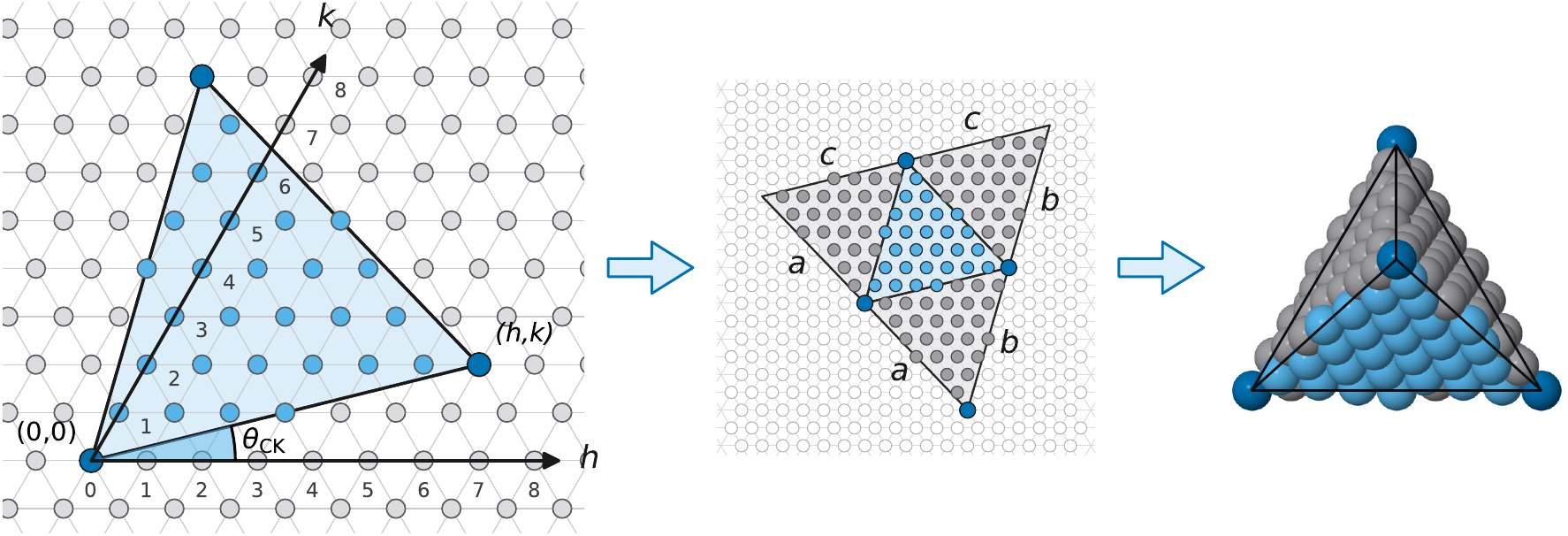}
    \caption{A tetrahedral shell obtained by cutting and folding four triangles. The shell in the figure is chiral of class Ch2 ($(h,k)=(6,2)$).}
    \label{fig:tetra_ck_shell}    
\end{figure}

Tetrahedral shells can be constructed using the same procedure as in the previous cases, as illustrated in Fig. \ref{fig:tetra_ck_shell}. The procedure can generate all shell types considered in previous sections. For shell types other than standard achiral shells, atoms may overlap along the sharp tetrahedral edges. 
For $(h,k) \neq (0,0)$, the number of atoms in the shell is given by Eq. (\ref{eq:ico_atom_shell}) with $n_f=4$.
The vertices of the shell can be truncated by setting \(\texttt{n\_ring}>0\).  Honeycomb shells are also possible for tetrahedra. No truncations are allowed for these shells. 

Multishell tetrahedra can also be assembled. Standard achiral tetrahedra are assembled using paths that advance along the coordinate axes in steps of four units, such as \((0,0)\to(4,0)\to(8,0)\to\cdots\). The sequence \((0,0)\to(4,0)\) produces a 35-atom tetrahedron. Inserting the intermediate steps \((1,0)\), \((2,0)\), and \((3,0)\) fills all tetrahedral interstitial sites. Chiral, Bergman, and anti-Mackay tetrahedral shells can also be assembled. Their assembly rules remain to be established.

Tetrahedral structures are found at equilibrium in small clusters \cite{Li2003science,Gruene2008science} such as Au$_{20}$, which is a cage cluster corresponding to the $(3,0)$ shell. Tetrahedra are also found in much larger nanoparticles as the result of growth kinetics phenomena \cite{Xia2021ncomms,Wang2013nanolett}. Generalized tetrahedal structures have also been proposed for binary clusters \cite{Roncaglia2024jpca}.

\subsection{BCC rhombic dodecahedra}
\begin{figure}[h!]
    \centering
    \includegraphics[width=1\linewidth]{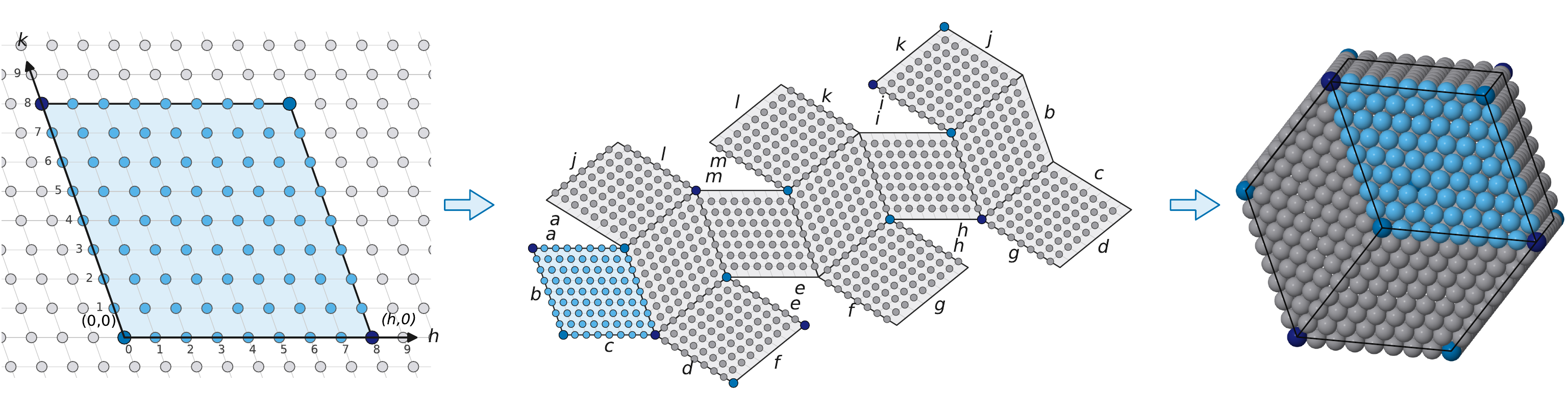}
    \caption{A rhombic dodecahedral shells obtained by cutting a net of 12 rhombic facets from a centered rectangular lattice.}
    \label{fig:rhdod_ck}
\end{figure}

Rhombic dodecahedral shells can be obtained from the centered rectangular lattice as shown in Fig. \ref{fig:rhdod_ck}. In this case, only achiral shells are considered, i.e. of the types $(h,0)$ and $(0,k)$. The number of atoms in the shell is given again by Eq. (\ref{eq:ico_atom_shell}) with $n_f=12$, and after having redefined $T$ as
\begin{equation}
    T= 2(h^2+k^2).
    \label{eq:T_BCC}
\end{equation}
The 14 vertices of a rhombic dodecahedron fall into two symmetry classes, with the six vertices where four faces meet being sharper than the eight vertices where three faces meet. 

\begin{figure}
    \centering
    \includegraphics[width=1\linewidth]{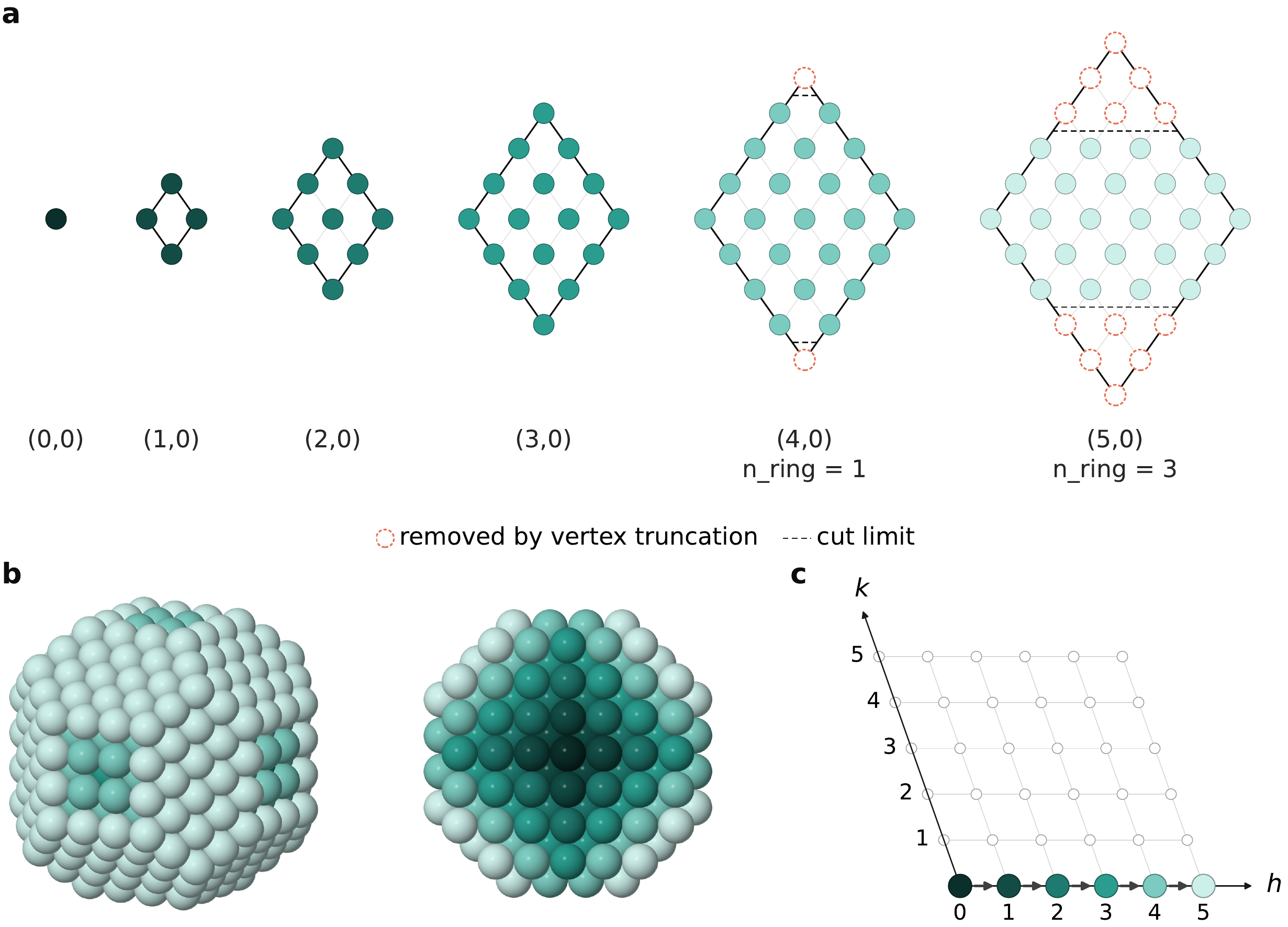}
    \caption{(a) Rhombic dodecahedral shells, with some of them presenting truncations at sharp vertices. (b) the shell are assembled into a truncated rhombic dodecahedron exposing 12 \{110\} hexagonal facets and 6  \{100\} square facets.}
    \label{fig:rhdod_shells_teal}
\end{figure}

The rhombic dodecahedron has 14 vertices, which can be subdivided into two groups of 6 and 8. 
The shell can be truncated at the six sharper vertices vertices by setting $\texttt{n\_ring}>0$ as in Fig. \ref{fig:rhdod_shells_teal}(a). The shells can be assembled into a BCC cluster as shown in  Fig. \ref{fig:rhdod_shells_teal}(b)

\subsection{BCC cubes}
\label{sec:cubes}
\begin{figure}
    \centering
    \includegraphics[width=1\linewidth]{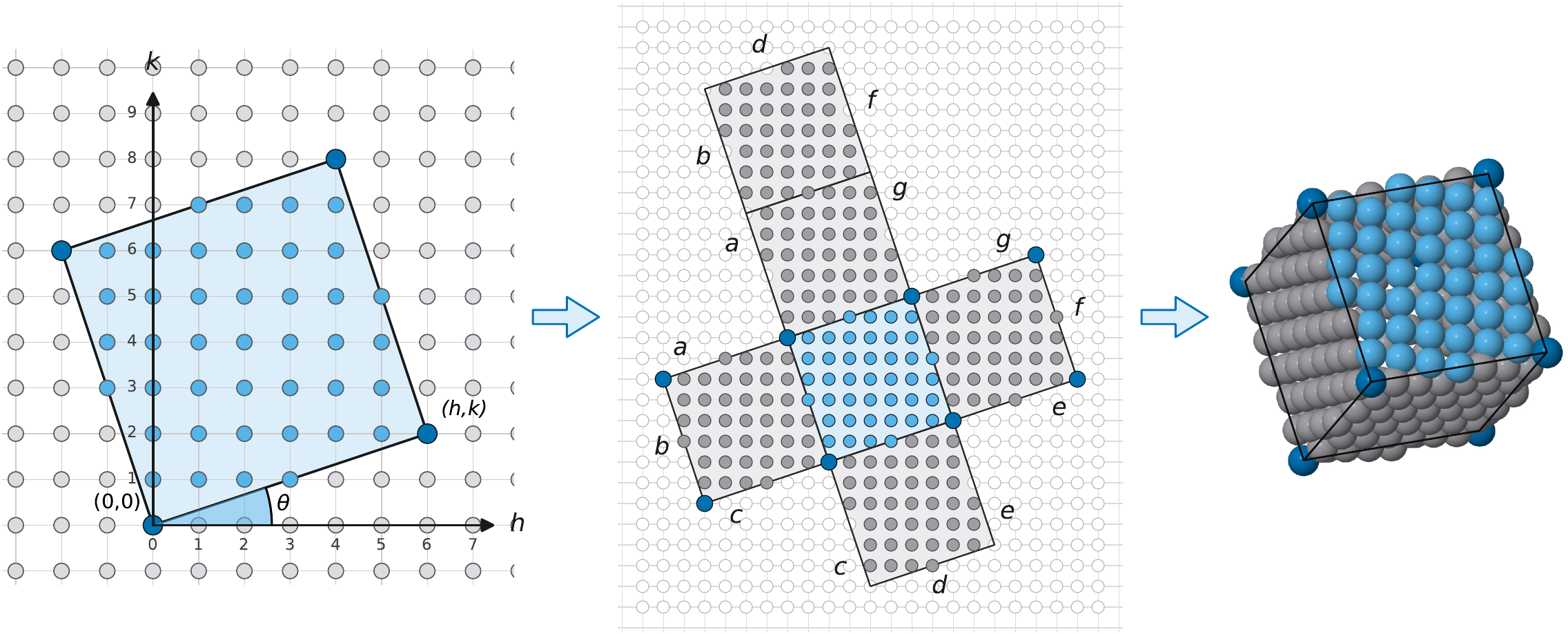}
    \caption{Cubic shells can be assembled by cutting and folding nets from a square lattice. The shell in the figure is chiral of class Ch2 ($(h,k)=(6,2)$).}
    \label{fig:cube_ck_shell}
\end{figure}

Cubic shells are assembled from nets in the square lattice (see Fig. \ref{fig:cube_ck_shell}). Achiral shells are obtained for $(h,0)$, $(0,k)$ and $(h,h)$, otherwise shells are chiral. The number of atoms in the shell is given by  Eq. (\ref{eq:ico_atom_shell}), with $n_f=6$ and $T$ given by Eq.(\ref{eq:T_BCC}). At variance with all other cases, here the distance $\texttt{d}$ does not correspond to the nearest-neighbor distance in the resulting BCC lattice, but to the second-neigbbor distance. The former is smaller than the latter by a factor $\sqrt{3}/2$.

All shells can be truncated by removing vertex atoms setting $\texttt{n\_ring}=1$.  For shells of $(h,0)$ or $(0,k)$ types, also edge truncations are allowed setting $\texttt{n\_edge}=1$. Deeper vertex or edge truncations are not allowed.

\begin{figure}
    \centering
    \includegraphics[width=1\linewidth]{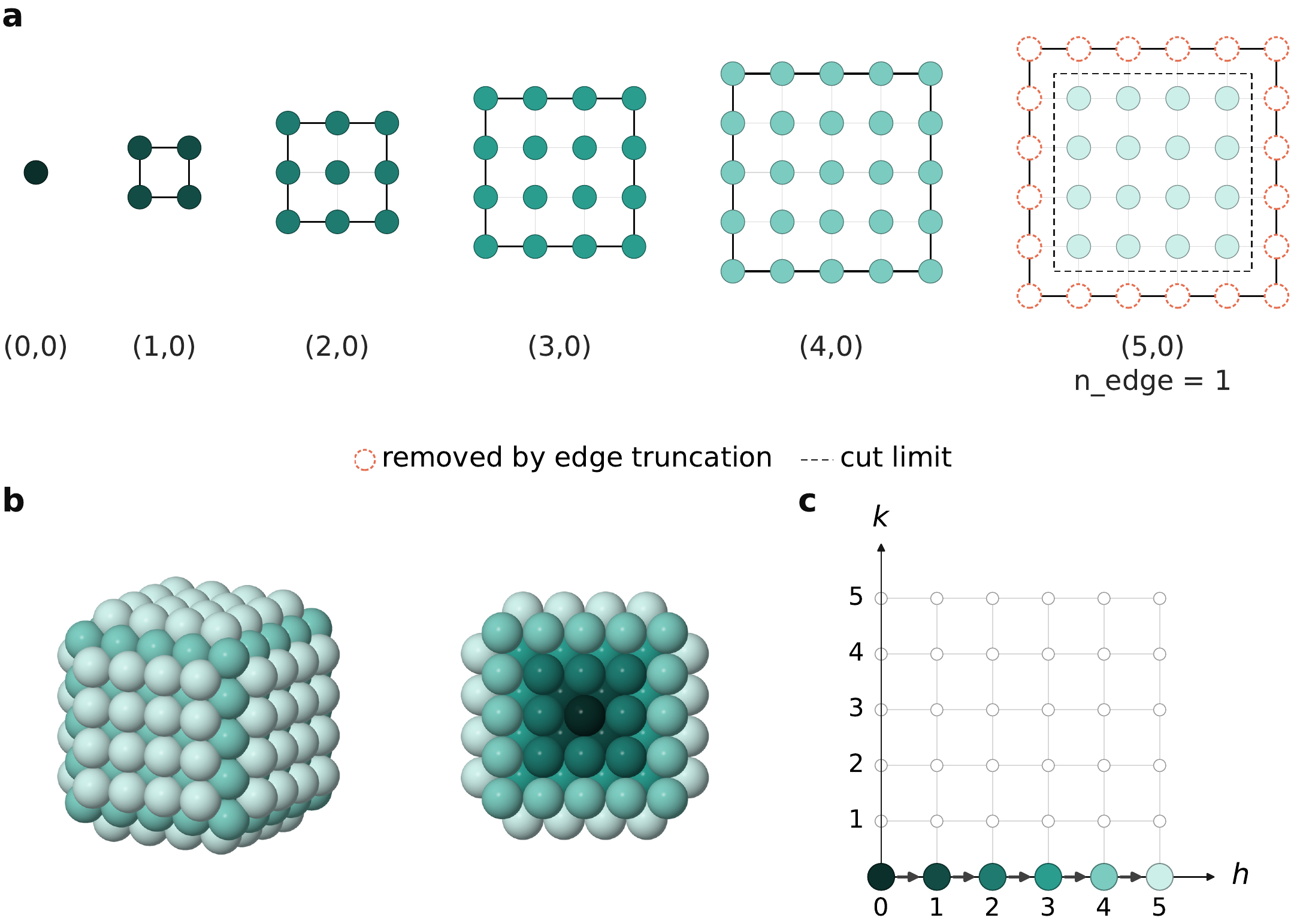}
    \caption{(a) Sequence of cubic shells with some examples of truncations. (b) Assembly of these shells into a BCC truncated cube. }
    \label{fig:cube_shells_teal}
\end{figure}

Cubic shells can be assembled into cubes by paths in the square lattice (see Fig. \ref{fig:cube_shells_teal}). Paths running along the coordinate axes by unitary steps assemble standard BCC cubes, as those observed in Fe nanoparticles \cite{Zhao2016ascnano,Vernieres2019as}. More complex paths can be considered. Steps of the types $(h,k)\to(h+1,k)$ or $(h,k)\to(h,k+1)$ are more likely to lead to physically reasonable structures, but the actual path rules are still to be investigated. Lattice mismatch is likely to be beneficial when changing chirality class from a shell to the next one. Chirality class Ch$n$ begins at point $(n,n)$, $n\geq0$, and then includes the points 
$(n,n+p)$ and $(n+q,n)$, with $p,q>0$.

\newpage

\section{Complementary geometric methods}

Complementary geometric methods are useful for constructing structures for which the shell-based approach, involving the cutting and folding of two-dimensional lattice nets followed by their assembly, is not convenient. This is particularly the case for structures with reduced symmetry, where a direct parametrization of the atomic arrangement may be more appropriate.

\subsection{Asymmetric FCC fivefold twins}

\begin{figure} [h!]
\centering
\includegraphics[width=1\linewidth]{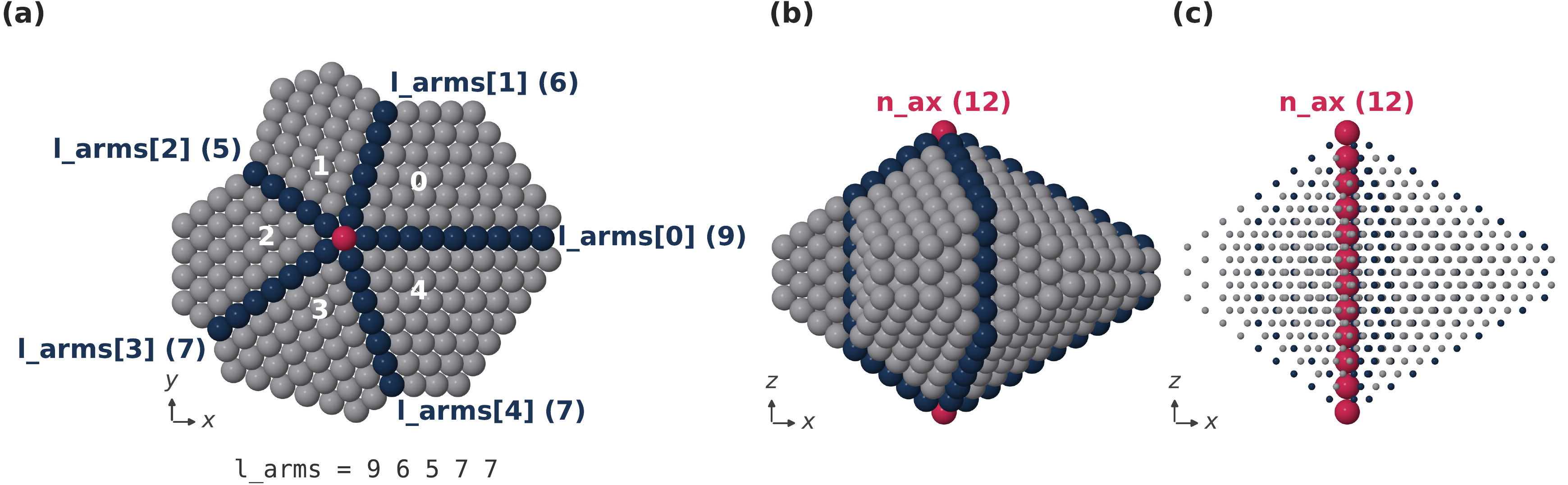}
\caption{A generic fivefold twin is formed by five sectors separated by twin planes whose atoms are colored in blue, as shown in the top view of the cluster of panel (a). The width of the \texttt{i}$^{th}$ twin plane ($\texttt{i} = 0, ..., 4$) corresponds to the length of its arm \texttt{l\_arms[i]}. The fivefold axis (atoms in red) has length \texttt{n\_ax}, as can be seen in panels (b,c).}
\label{fig:fcc_deca_par}
\end{figure}

\begin{figure} [h!]
\centering
\includegraphics[width=1\linewidth]{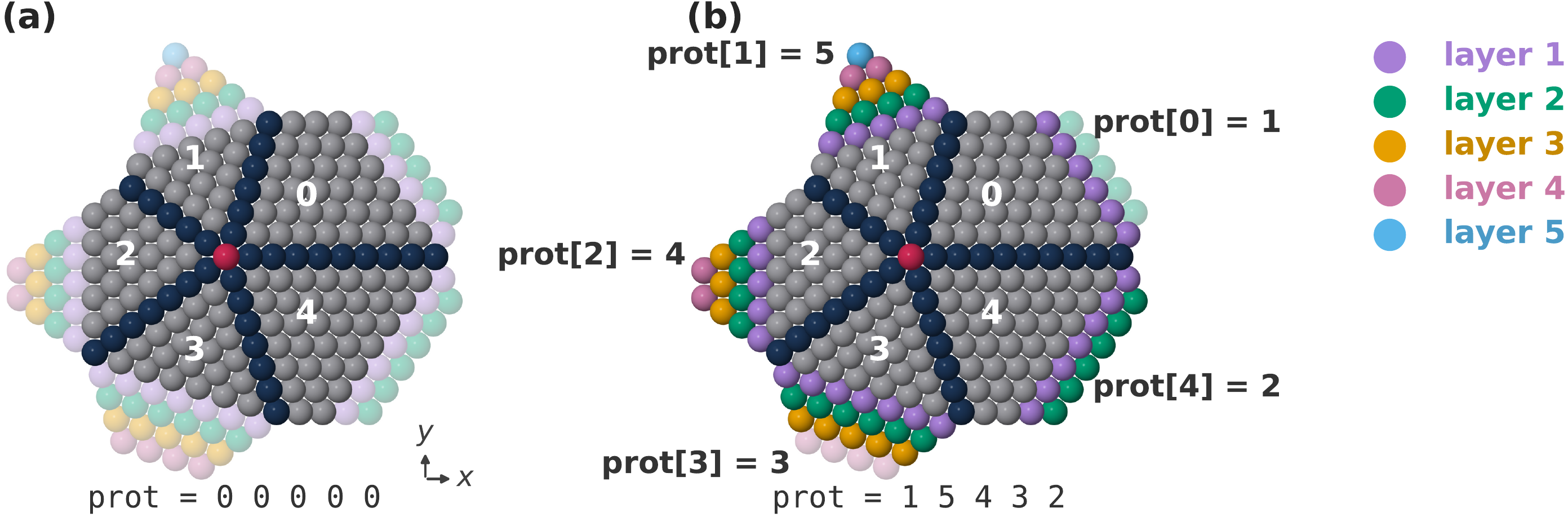}
\caption{ In panel (a), the maximum extension of the protrusions is shown by colored atoms with desaturated tones to provide a neutral background. In panel (b) selected spheres are highlighted by restoring their fully saturated, standard coloration to show a possible example of the extension of the protrusions.}
\label{fig:fcc_deca_prot}
\end{figure}

\begin{figure} [h!]
\includegraphics[width=1\linewidth]{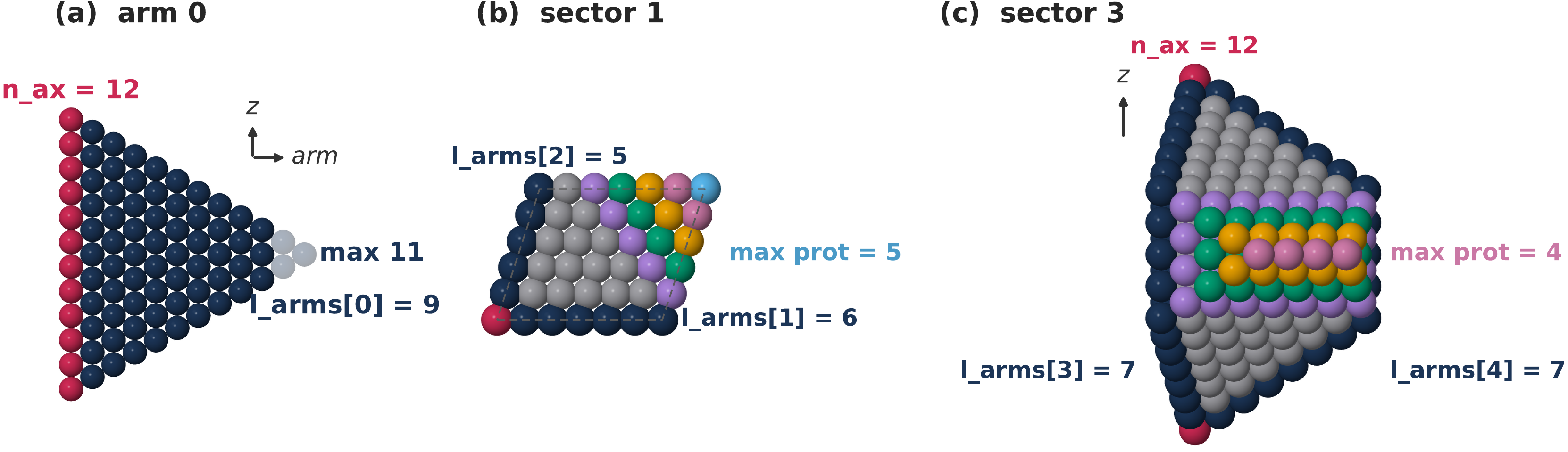}
\caption{Explanation of the constraints imposed by eqs. (\ref{eq:constraints}a,b,c). }
\label{fig:fcc_deca_constrain}
\end{figure}

\begin{figure} [h!]
\centering
\includegraphics[width=8.cm]{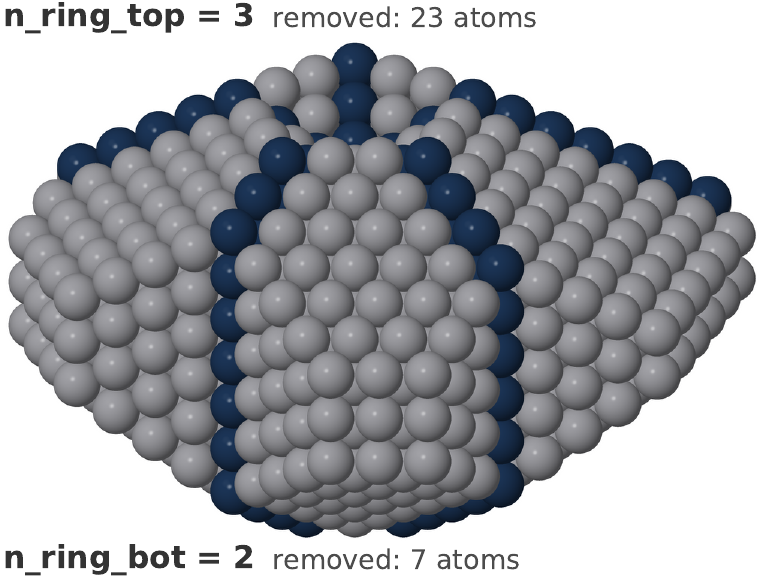}
\caption{Truncations of the apical vertices of a fivefold twin.}
\label{fig:fcc_deca_chui}
\end{figure}

An asymmetric fivefold twin is made of five sectors, indexed by $\texttt{i}=0,...,4$, separated by twin planes in such a way that the perimeter of the base may have convex and concave corners, but no kinks. Asymmetric fivefold twins with off-center axis were observed in experiments, for example in Ref. \cite{Nelli2020nanoscale}.
The fivefold twin is defined by a set of eleven parameters as shown in Figs. \ref{fig:fcc_deca_par},\ref{fig:fcc_deca_prot}.
These parameters include the number of atoms along the fivefold axis \texttt{n\_ax} and the lengths of the arms \texttt{l\_arms[i]}. The lengths of the arms do not count the central atom of the fivefold axis.
In addition, the number of layers in the protrusions must be specified by \texttt{prot[i]}, as shown in Fig. \ref{fig:fcc_deca_prot}. There are three constraints that must be satisfied by these parameters, as explained in Fig. \ref{fig:fcc_deca_constrain}:
\begin{subequations}
\label{eq:constraints} 
\begin{eqnarray}
\texttt{l\_arms[i]} &<&  \texttt{n\_ax} \\  
\texttt{prot[i]} &\leq&  \min(\texttt{l\_arms[i]}, \texttt{l\_arms[i+1]}) \\ 
\texttt{prot[i]} &<&  \texttt{n\_ax} -\max(\texttt{l\_arms[i]}, \texttt{l\_arms[i+1]}). 
\end{eqnarray}
\end{subequations}
An additional truncation can be made at the top and bottom vertices in the same spirit as in the vertex-truncated icosahedron, i.e. by specifying the values of \texttt{n\_ring\_top} and \texttt{n\_ring\_bot} (Fig. \ref{fig:fcc_deca_chui}). 

The usual Marks truncated decahedra, which retain the full fivefold symmetry around the axis, are usually built by specifying the three integer parameters $m,n,p$ \cite{Baletto2005rmp}, where $m$ and $n$ measure the sides of the \{100\}-like facets, and $p$ the depth of the reentrance, with the convention that $p=1$ corresponds to no reentrance at all. To obtain these structures within our scheme, one chooses the same \texttt{l\_arms} and \texttt{prot} for all sectors. The parameters $m,n,p$ turn out to be
\begin{subequations}
\label{eq_mnp}
\begin{eqnarray}
    m & = & \texttt{l\_arms} - \texttt{prot} + 1 \\
    n & = & \texttt{n\_ax} - \texttt{l\_arms} - \texttt{prot} \\
    p & = & \texttt{prot} + 1
\end{eqnarray}    
\end{subequations}
which can be inverted to give
\begin{subequations}
\label{eq_mnp_inv}
\begin{eqnarray}
    \texttt{n\_ax} & = & m + n + 2 p - 3\\
    \texttt{l\_arms} & = & m + p -2 \\
    \texttt{prot} & = & p - 1.
\end{eqnarray}    
\end{subequations}
The standard Ino decahedron \cite{Ino1969} is recovered by putting $\texttt{prot} = 0$ for all sectors.

\subsection{FCC structures with a single twin plane}
\begin{figure} [h!]
\centering
\includegraphics[width=12.cm]{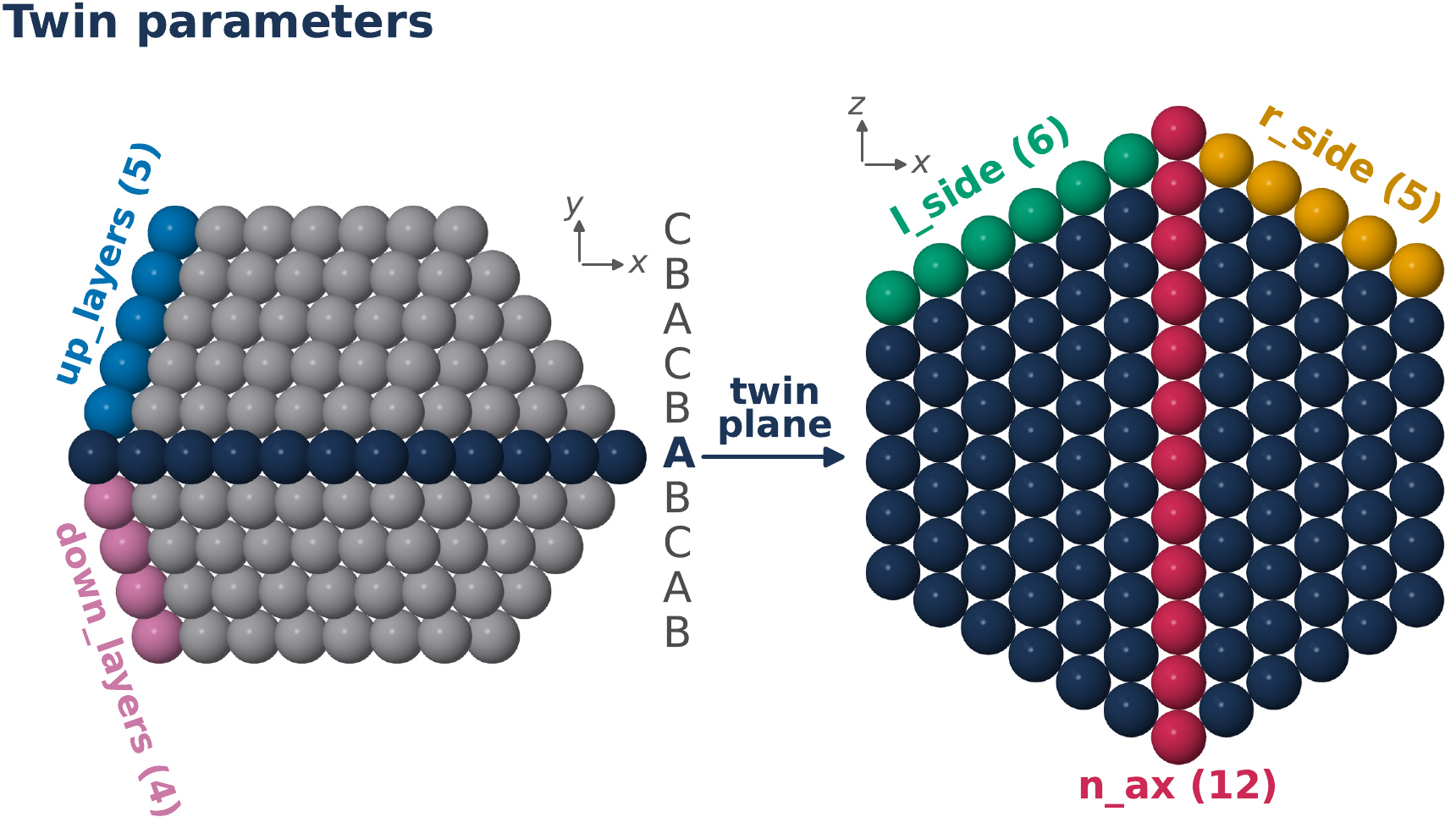}
\caption{Left panel: side view of an FCC cluster with a single twin plane. Right panel: view of the twin plane.}
\label{fig:fcc_twin}
\end{figure}

Here we consider singly twinned FCC clusters comprising two crystalline domains separated by a coherent \{111\} twin boundary, as shown in Fig. \ref{fig:fcc_twin}. On both sides of the twin plane, ABC stacking sequences are formed. The twin plane is defined by specifying the number of atoms along its axis \texttt{n\_ax} and the number of atomic rows on the right and left sides (\texttt{r\_side} and \texttt{l\_side}), with $\texttt{r\_side}, \texttt{l\_side} < \texttt{n\_ax}$.
The structure is then completed by specifying the number of layers below and above the twin plane (\texttt{down\_layers} and \texttt{up\_layers}), which must not exceed \texttt{r\_side}. Twins with a triangular base can be built by setting $\texttt{l\_side}=0$.

\begin{figure} [h!]
\includegraphics[width=12.cm]{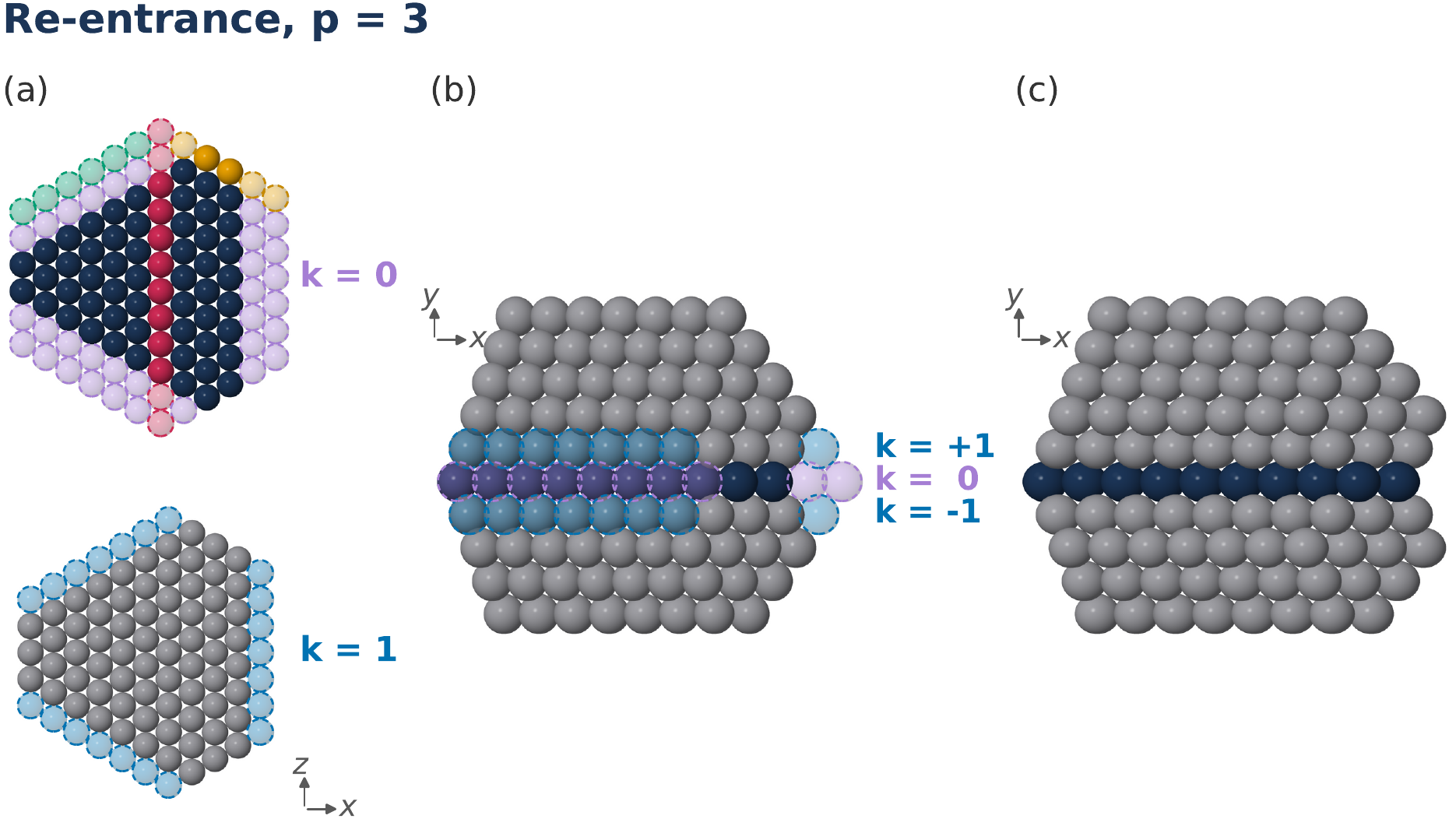}
\caption{Example of a reentrance along the perimeter of the twin plane of the FCC twin. The depth of the reentrance is given by   $\texttt{p}=3$.}
\label{fig:fcc_twin_m3}
\end{figure}

Truncations around the twin planes are possible in the same spirit as the truncations of Marks decahedra \cite{Marks1994rpp}. These truncations are made where two \{100\} facets meet. The depth of the truncations is given by the variable \texttt{p} with \texttt{p = 1} corresponding to no truncation at all, as in the case of Marks decahedra.  In Fig. \ref{fig:fcc_twin_m3} we show truncations with $\texttt{p}=3$.

\subsection{HCP truncated bipyramids and towers}
The construction of HCP truncated bipyramids and towers is analogous to that of FCC single twins. At variance with the FCC case, the double distance between close-packed planes
\texttt{chcp} can be changed with respect to its default value, which corresponds to a ratio $\texttt{c}/\texttt{dnn}=\sqrt{8/3}$, where \texttt{dnn} is the distance between nearest neighbors in the close packed plane in \AA. 

\begin{figure} [h!]
\includegraphics[width=12.cm]{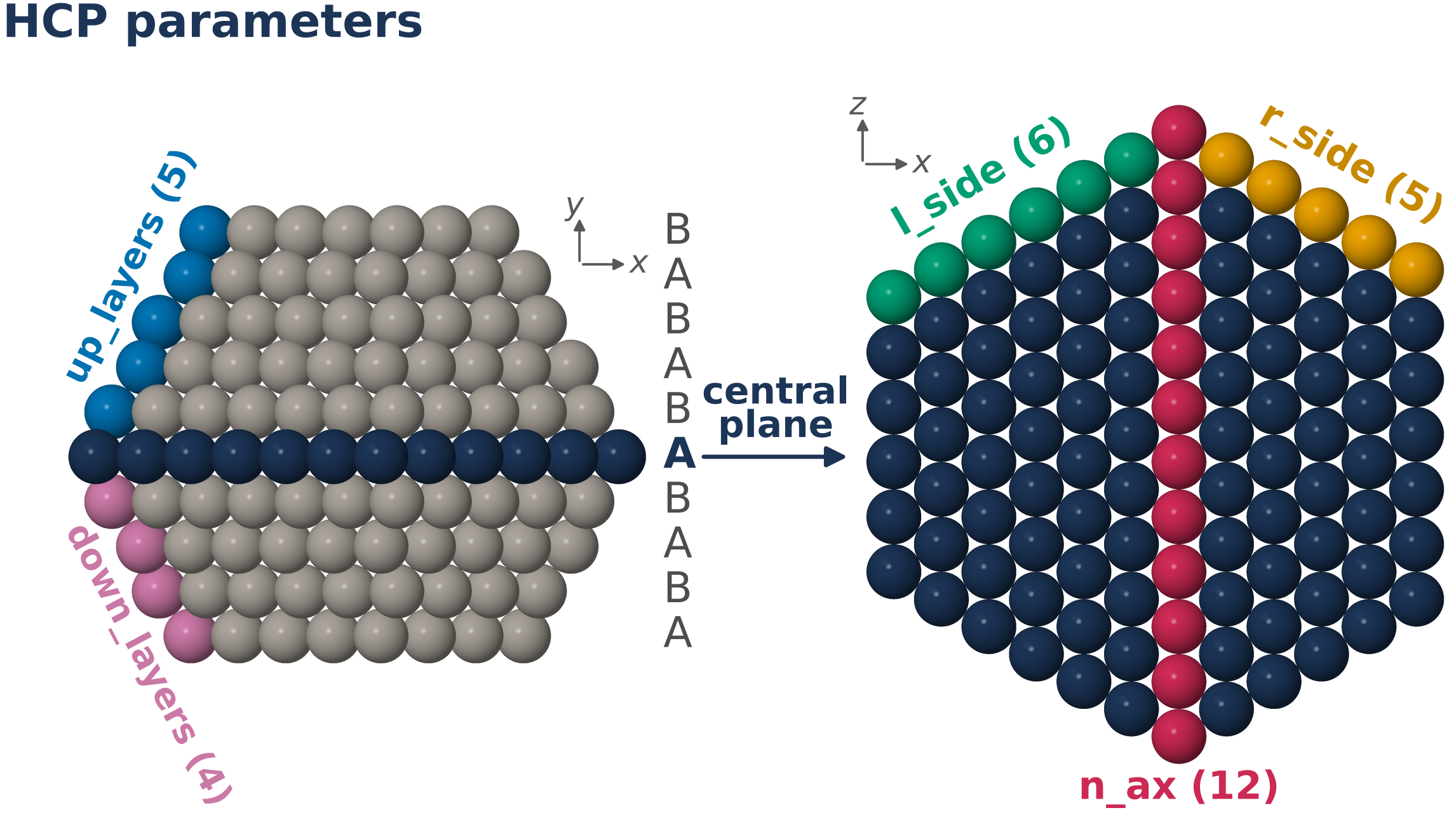}
\caption{Left panel: side view of an HCP truncated bipyramid. Right panel: view of the basal plane.}
\label{fig:hcp_bp}
\end{figure}

HCP truncated bipyramids can be constructed by setting \texttt{mode} to \texttt{bipyramid}.
These bipyramids are formed by stacking (0001) planes on both sides of the the basal plane, as shown in Fig. \ref{fig:hcp_bp}. The resulting stacking sequence is ...ABABAB.... . The basal plane is defined by specifying the number of atoms along its axis \texttt{n\_ax} and the number of atomic rows on the right and left sides (\texttt{r\_side} and \texttt{l\_side}). The structure is then completed with the number of layers below and above the basal plane (\texttt{down\_layers} and \texttt{up\_layers}). 
The constraint on these parameters is
\begin{equation}
    \texttt{down\_layers}, \texttt{up\_layers} \leq \texttt{r\_side} + \texttt{l\_side}.
\end{equation}
No lateral truncations are allowed.

HCP towers are obtained by setting \texttt{mode} to \texttt{tower}. The towers consist of a set of replicas of the basal plane in  ...ABABAB.... sequence whose number is set by \texttt{down\_layers} and \texttt{up\_layers}, on which there are no constraints.

\subsection{Asymmetric truncated octahedra}
\begin{figure} [h!]
\includegraphics[width=12.cm]{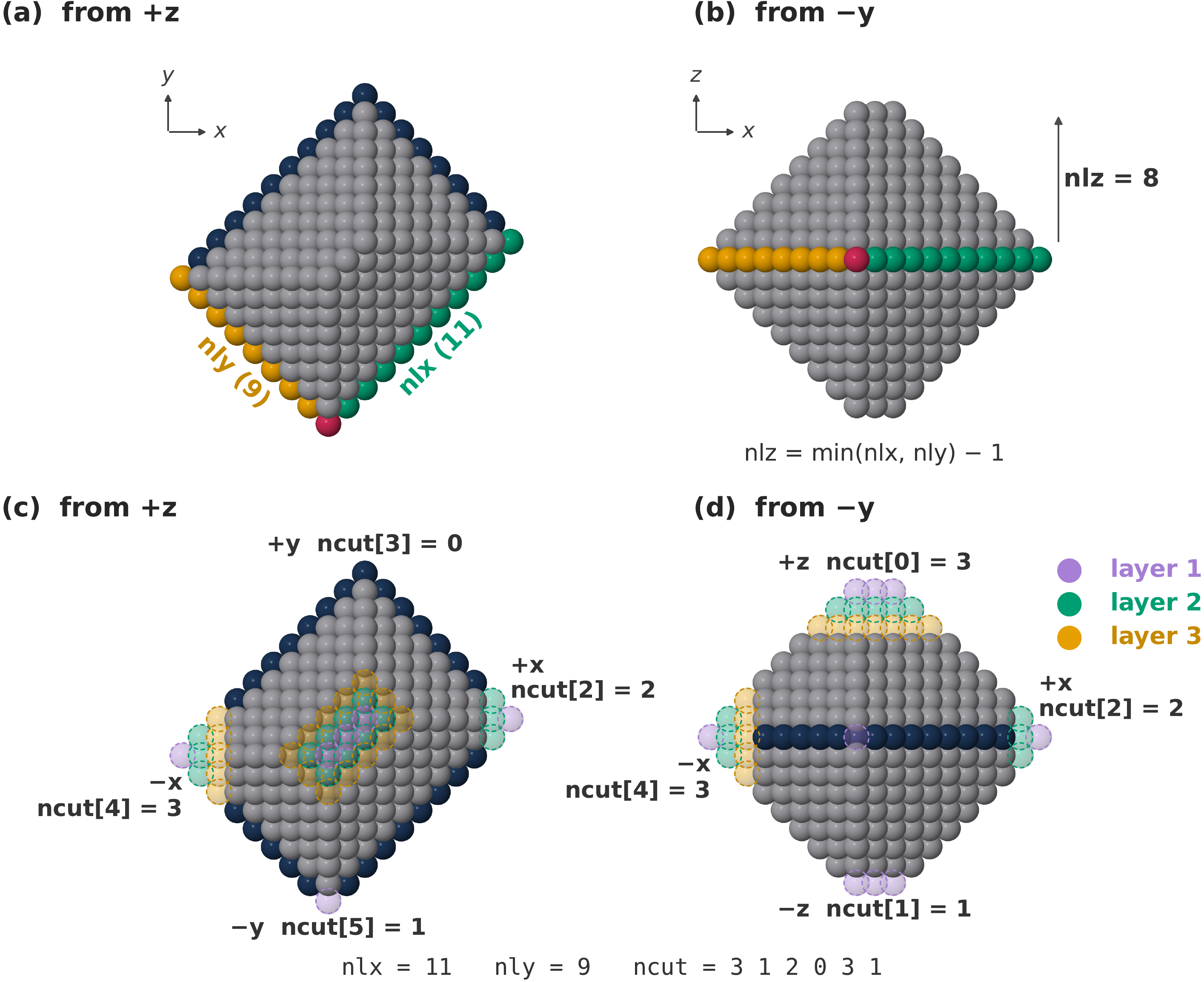}
\caption{Panels (a) and (b) show the parameters of the complete octahedron. Panels (c) and (d) show the parameters of the truncations of vertices.}
\label{fig:fcc_octa}
\end{figure}

The complete FCC octahedron is specified by the number of atoms along the sides \texttt{nlx} and \texttt{nly} of its rectangular basal plane (see Fig. \ref{fig:fcc_octa}). The number of atomic layers of both pyramids on the sides of the basal plane is $\texttt{nlz} = \min(\texttt{nlx},\texttt{nly})-1$.  The six vertices are numbered by $\texttt{i}=0,...,5$. They can be independently truncated by \texttt{ncut[i]} layers, with $\texttt{ncut}=0$ corresponding to no truncation. 

\subsection{BCC rhombic dodecahedra with asymmetric truncations}
\label{sec_rhdod}
\begin{figure} [h!]
\includegraphics[width=12.cm]{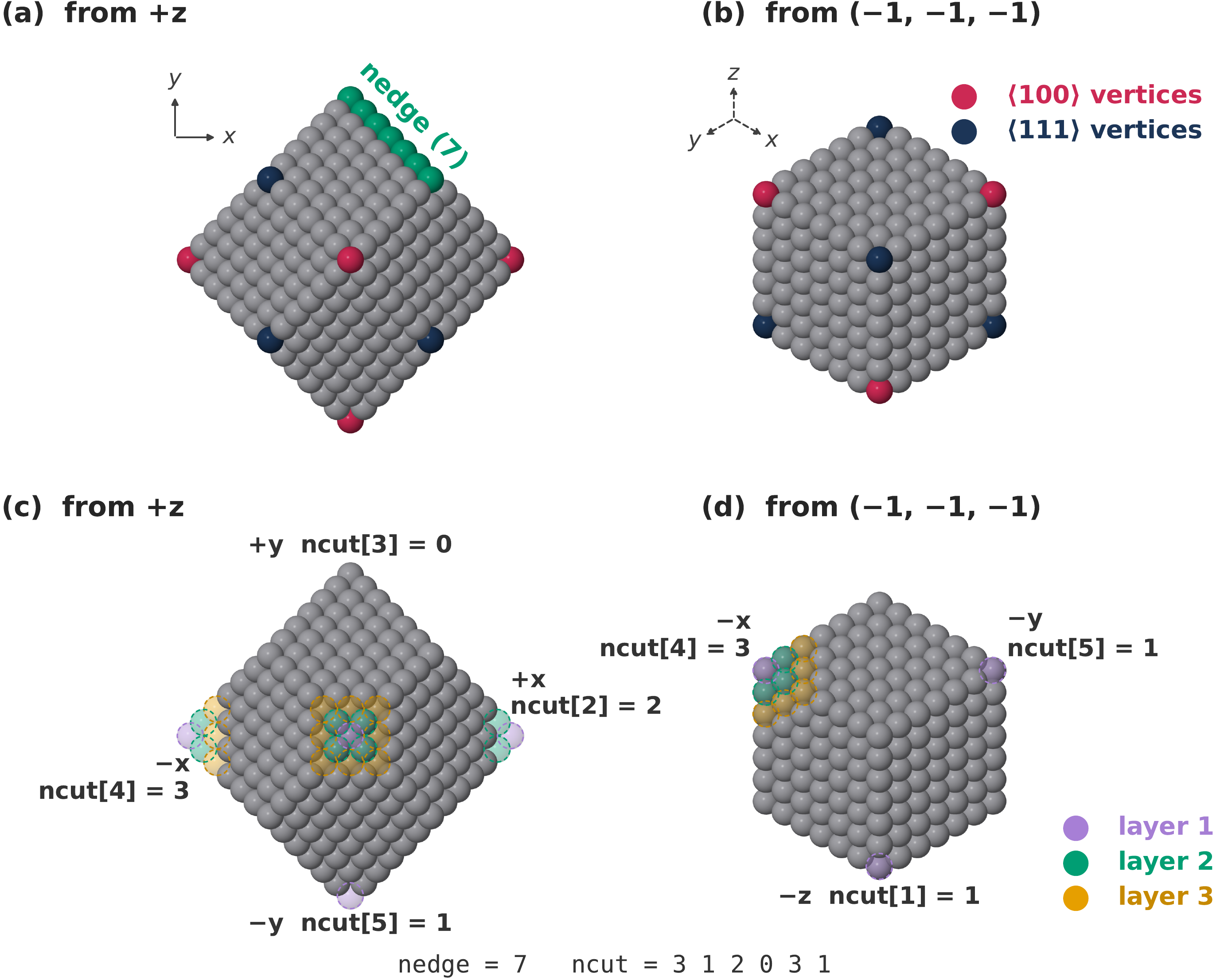}
\caption{Panels (a) and (b) show a rhombic dodecahedron with \texttt{nedge} atoms on its edges. Panels (c) and (d) show the independent cuts at the $\langle 100 \rangle$  vertices.}
\label{fig:bcc_rh_asym}
\end{figure}

Asymmetric truncations are also allowed at $\langle 100 \rangle$ vertices of BCC rhombic dodecahedra. The edges of the dodecahedron have length \texttt{nedge}. The truncations are specified by the variables \texttt{ncut[i]} with $\texttt{i}=0,...,5$ as shown in Fig. \ref{fig:bcc_rh_asym}. Also in this case, $\texttt{ncut}=0$ corresponds to no truncation.

\subsection{BCC@FCC core@shell tetrakis hexahedra}
The BCC@FCC tetrakis hexahedra are made of a rhombic dodecahedral core, six FCC pyramids on top of the \{100\} facets and possibly by additional atoms on the junctions between the pyramids. The core can be asymmetrically cut as explained in Section \ref{sec_rhdod}. The vertices FCC pyramids can be cut by setting $\texttt{pyr\_cut[i]} \neq 0$, for $\texttt{i}=0,...,5$. Junction atoms are placed by setting $\texttt{overhang} = 1$.  Note that the perfect tetrakis hexahedral geometry is obtained by building a cubic core and putting  $\texttt{pyr\_cut[i]} = 0$.  If the first neighbor distance in the FCC lattice is equal the second neighbor distance in the BCC lattice, there is perfect match between at the \{100\} interfaces, where FCC and BCC lattices are rotated by 45 degrees relative to one another. Structures belonging to this motif have been experimentally observed in Fe@Au nanoparticles \cite{Langlois2015nl}, where this matching is almost perfect.

\begin{figure} [h!]
\includegraphics[width=1\linewidth]{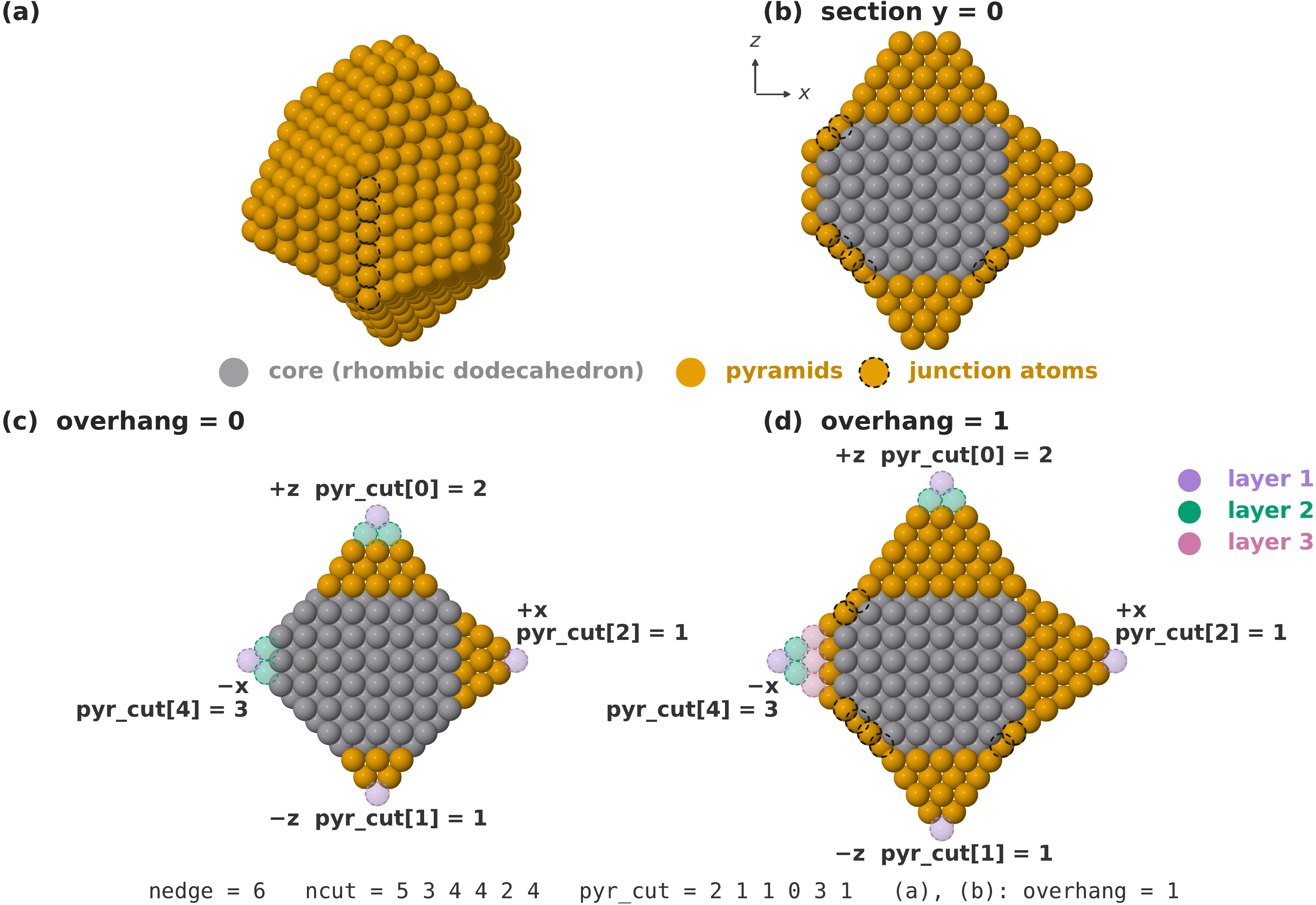}
\caption{Panels (a) and (b) show the surface of the tetrakis hexahedron and a cross section of the same structure. In the cross section, the BCC core is visible. Junction atoms are encircled. Panels (c) and (d) show how the FCC pyramids are cut and how junction atoms can be removed.} 
\label{fig:tetrakis}
\end{figure}

\subsection{Spherical cuts and shells of neighbors of FCC, BCC and HCP lattices}

\begin{figure} [h!]
    \centering
    \includegraphics[width=1\linewidth]{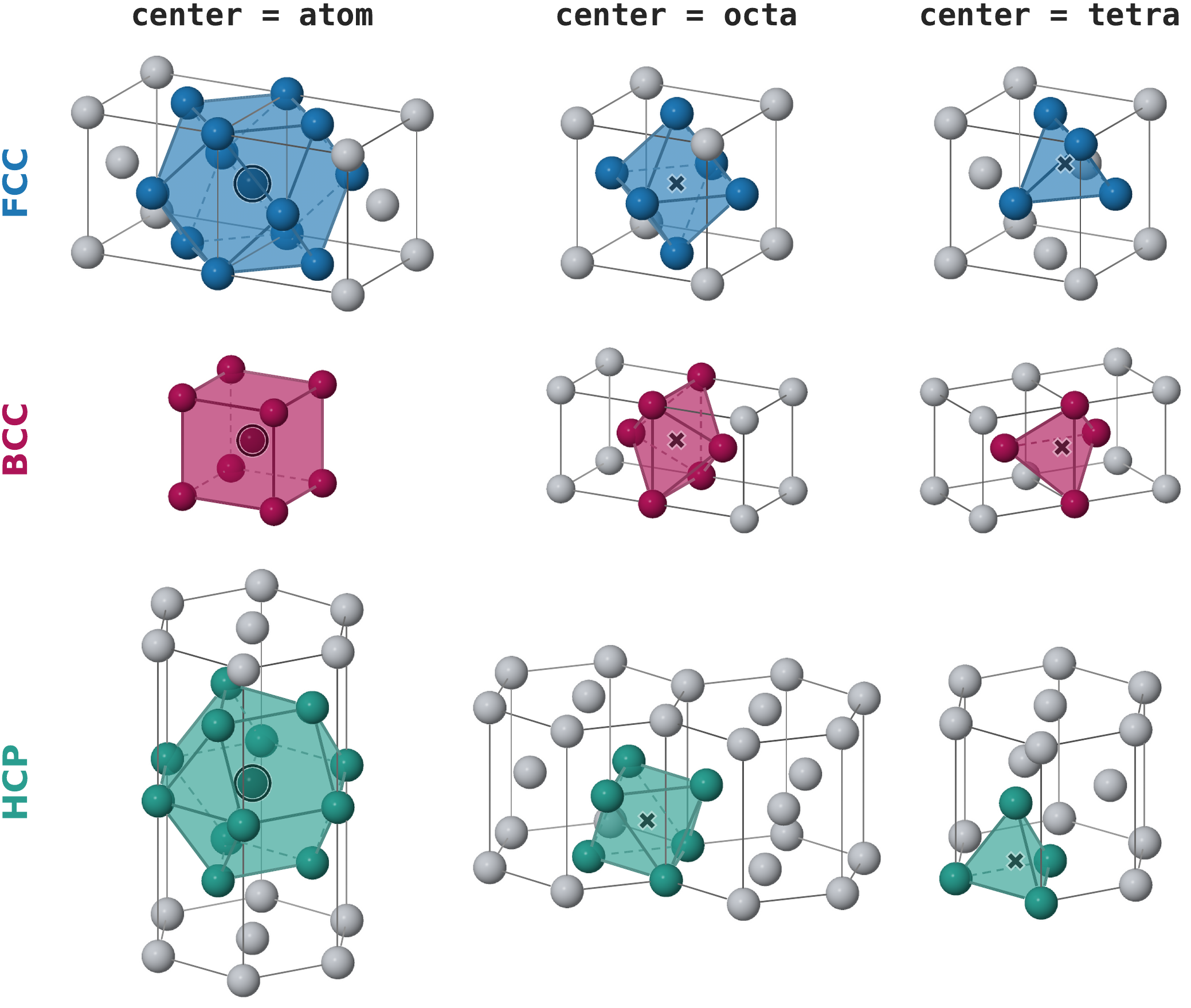} 
    \caption{The spherical cuts can be centered on atom sites or on octahedral and tetrahedral interstitial sites.}
    \label{fig:sphere_centres}
\end{figure}

Here we consider fragments of bulk FCC, BCC and HCP lattices obtained from a central reference site. These types of clusters are obtained by setting the variable \texttt{geometry} to \texttt{sphere}. The HCP lattice is of the perfect type, i.e. with $c/a=\sqrt{8/3}$. In ACF, the lattice is set by giving the values \texttt{fcc}, \texttt{bcc} and \texttt{hcp} to the \texttt{lattice} variable.
This reference site can correspond either to a lattice site or to an interstitial site (Fig. \ref{fig:sphere_centres}). There are two types of interstitials, octahedral and tetrahedral ones, depending on the coordination with the surrounding atoms. The reference site is specified by setting the variable \texttt{center} to \texttt{atom}, \texttt{octa} and \texttt{tetra}.

\begin{figure} [h!]
\includegraphics[width=1\linewidth]{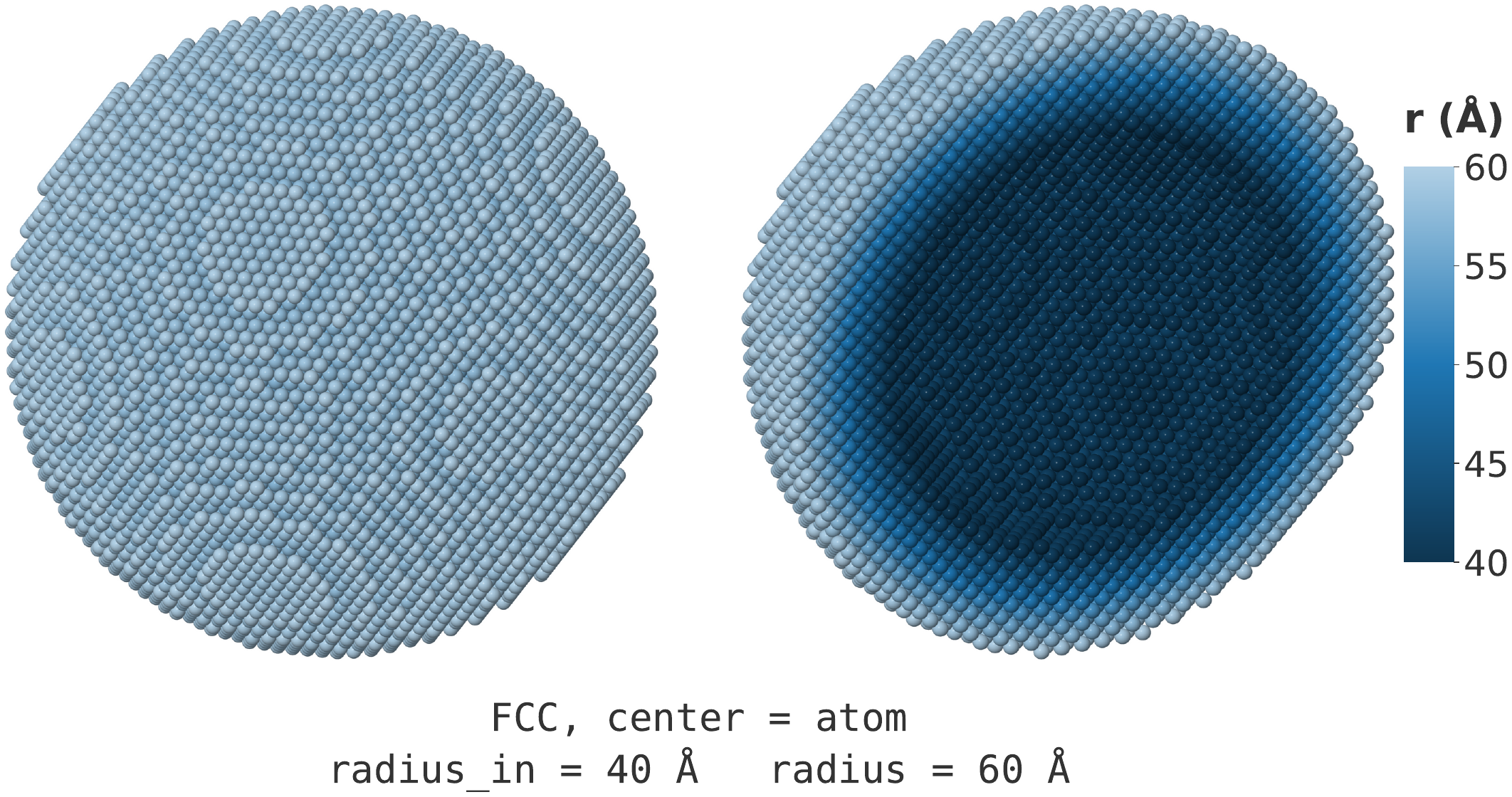}
\caption{An example of hollow sphere} 
\label{fig:sphere_big}
\end{figure}

\begin{figure} [h!]
\includegraphics[width=1\linewidth]{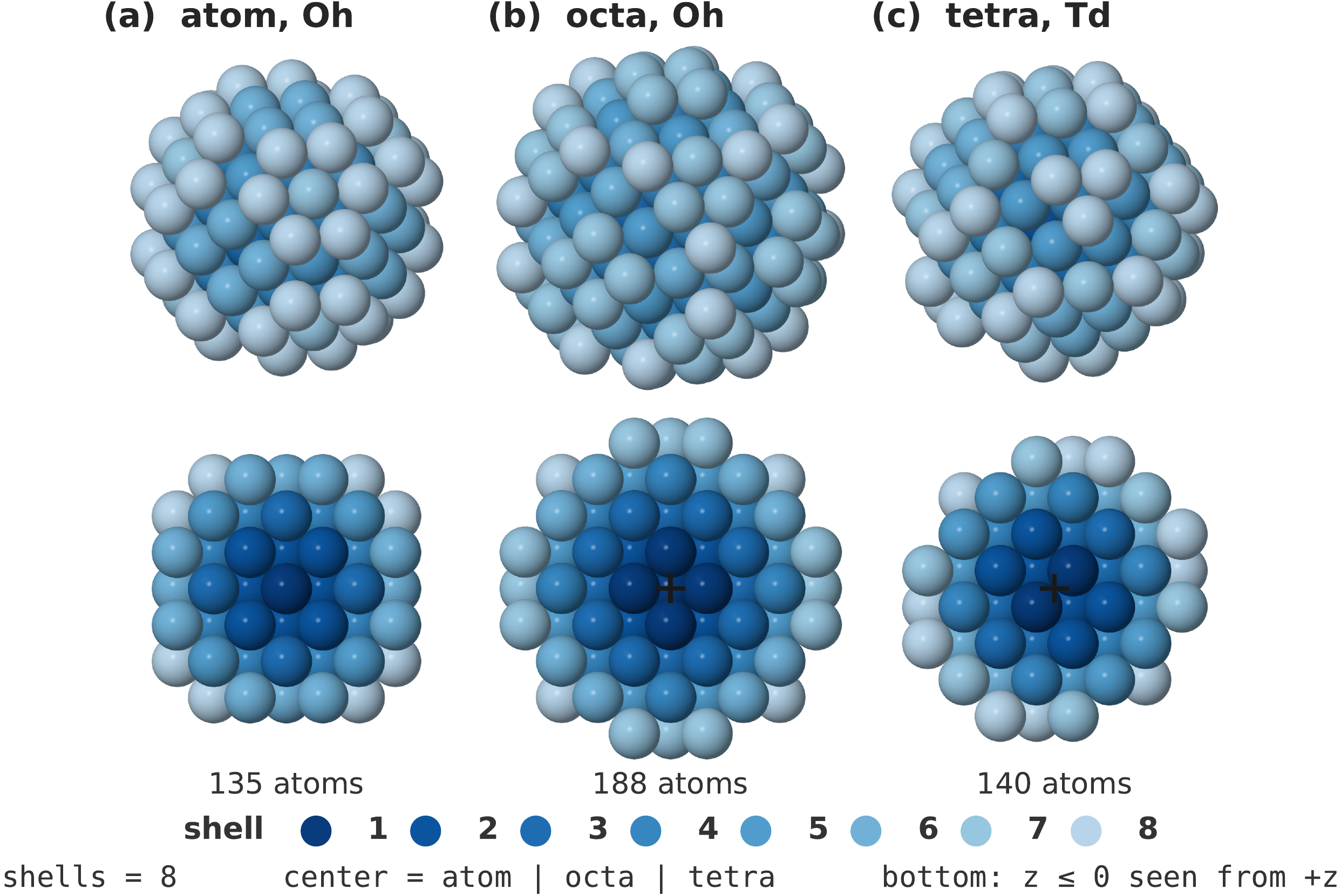}
\caption{Examples of clusters obtained by shells of neighbors around the reference site.} 
\label{fig:sphere_shells}
\end{figure}

In the case of fragments of spherical symmetry (Fig. \ref{fig:sphere_big}), one has to specify, besides the central reference, the external radius and the internal radius of the fragment,  \texttt{radius} and \texttt{radius\_in} respectively, so that the resulting cluster will comprise all atoms contained in the hollow sphere. In the case of the construction by means of shells of neighbors (Fig. \ref{fig:sphere_shells}), one has to specify the number of shells (variable \texttt{shells}) must be retained around the reference site.

Even though spherical cuts are not likely to correspond to lowest energy structures of atomic aggregates, they may be a reasonable approximation to the shape of relatively large clusters at high temperatures.

\section{Conclusions}\label{sec13}

In this work, we have developed a unified geometric framework for constructing and assembling atomic shells across several cluster families. In particular, we have extended the shell-by-shell construction developed for icosahedral clusters to decahedral, octahedral, tetrahedral, rhombic dodecahedral, and cubic clusters. Individual shells are constructed by cutting and folding nets from the appropriate two-dimensional lattice, and sequences of shells are represented as paths on that lattice. This representation recovers standard packing sequences and enables the systematic exploration of generalized architectures, with control over composition, nearest-neighbor distances, and truncations at the level of individual shells.

Complementary geometric methods extend this approach to structures that benefit from a direct, geometry-specific parametrization, particularly those with reduced symmetry. These include asymmetric fivefold twins with independently adjustable sectors and BCC@FCC core–shell particles with independent truncations of the core and the outer pyramids. 

AtomClusterForge (ACF) implements both strategies in a single C++ program. The choice of geometry selects the corresponding construction method and its input parameters. The software repository \cite{AtomClusterForge} includes a user guide and example input and output files for each method.

The generated structures can serve as starting configurations for atomistic calculations, as illustrated by the DFT relaxations of icosahedral clusters reported in Ref. \cite{Canestrari2025ncomms}. They can also provide reference models for interpreting transmission electron microscopy images and guide the design of new nanomaterials by identifying geometrically plausible architectures for further investigation.

The physical stability of many of these configurations remains to be assessed for specific materials. While standard packing sequences are recovered, the assembly rules for some generalized shell families remain to be characterized. In real systems, the compatibility of successive shells depends on interatomic interactions, which also determine the stability and dynamical behavior of the resulting structures. We are investigating these closely related aspects for specific materials, with particular attention to how differences in atomic sizes affect the packing of shells and how the resulting configurations evolve upon relaxation. By making the underlying geometric choices explicit and adjustable, ACF provides a basis for these investigations and for the systematic exploration of a broader range of cluster architectures.

\backmatter


\bmhead{Acknowledgements} The authors acknowledge networking support from the International Research Network Nanoalloy of CNRS.

\section*{Declarations}

\begin{itemize}
\item Funding No funding was received to assist with the preparation of this manuscript.
\item Competing interests R.F. is an Associate Editor of Journal of Nanoparticle Research and was not involved in the editorial review or the decision to publish this article. The remaining authors declare that they have no competing interests.
\item Ethics approval and consent to participate Not applicable
\item Consent for publication Not applicable
\item Data availability All data generated or analyzed during this study are included in this published article and in the publicly available repository \url{https://doi.org/10.5281/zenodo.25496253}.
\item Materials availability Not applicable
\item Code availability The AtomClusterForge source code is publicly available at \url{https://doi.org/10.5281/zenodo.25496253}. The version used to generate the results reported in this article is archived at \url{https://doi.org/10.5281/zenodo.25496254}. The repository includes a user guide and example input and output files for all supported structure types.
\item Author contribution S.F: methodology, software, data curation, validation, writing -- review and editing. M.P.R. methodology, software, writing -- review and editing. D.N. conceptualization, methodology, supervision, writing -- review and editing. R.F. conceptualization, methodology, supervision, writing -- first draft.
\end{itemize}

\noindent

\begin{appendices}

\section{Relationship between decahedral shells}
\label{app:deca}

Consider the decahedral shells $(h,k)$ and $(h+1,k)$, with
$h>k\geq 0$, belonging to the same class Ch$k$ and constructed
with the same nearest-neighbor distance \texttt{d}.
For an unshifted shell, the height $H$ of each pentagonal
pyramid is related to its edge length $L$ by
\begin{equation}
    H=\alpha L,
    \qquad
    \alpha=\sqrt{\frac{5-\sqrt{5}}{10}}
    \simeq 0.5257,
\end{equation}
where
\begin{equation}
    L=\texttt{d}\sqrt{T},
\end{equation}
and $T$ is the triangulation number defined in
Eq.~(\ref{eq:t}). The difference between the heights of
the two shells is therefore
\begin{equation}
    \Delta H
    =\alpha\texttt{d}
    \left(\sqrt{T_{h+1,k}}-\sqrt{T_{h,k}}\right).
\end{equation}
Setting
\begin{equation}
    \texttt{dz}=2\Delta H
\end{equation}
for the smaller shell displaces its upper and lower caps
by $+\Delta H$ and $-\Delta H$, respectively, aligning
their apices with those of the larger, unshifted shell.

A better superposition is then obtained by rotating the smaller shell.
We recall that the angle $\theta_{\mathrm{CK}}$ between the $h$ axis
and the segment joining the origin to $(h,k)$ satisfies
\begin{equation}
    \cos\theta_{\mathrm{CK}}(h,k)
    =\frac{2h+k}{2\sqrt{T_{h,k}}}.
\end{equation}
The smaller shell is rotated clockwise about the fivefold axis by \(\Delta\theta_{\mathrm{CK}}\), as viewed from the positive \(z\) axis toward the centre
\begin{equation}
    \Delta\theta_{\mathrm{CK}}
    =\theta_{\mathrm{CK}}(h,k)
    -\theta_{\mathrm{CK}}(h+1,k).
\end{equation}
After suitable truncations, these adjustments can
bring the retained atomic configurations into approximate
spatial coincidence. For $k=0$, no rotation is required and the appropriately
truncated shells coincide exactly. 

The same construction
applies to the enantiomeric pair $(h,k)$ and $(h,k+1)$,
with $k>h$, but with the opposite sense of rotation
(counterclockwise for the same viewing direction).
In this case, exact coincidence is recovered for $h=0$.

This geometric correspondence is useful for constructing
related initial configurations for subsequent relaxation
under material-specific interatomic interactions.
\end{appendices}



\begin{thebibliography}{44}
\ifx \bisbn   \undefined \def \bisbn  #1{ISBN #1}\fi
\ifx \binits  \undefined \def \binits#1{#1}\fi
\ifx \bauthor  \undefined \def \bauthor#1{#1}\fi
\ifx \batitle  \undefined \def \batitle#1{#1}\fi
\ifx \bjtitle  \undefined \def \bjtitle#1{#1}\fi
\ifx \bvolume  \undefined \def \bvolume#1{\textbf{#1}}\fi
\ifx \byear  \undefined \def \byear#1{#1}\fi
\ifx \bissue  \undefined \def \bissue#1{#1}\fi
\ifx \bfpage  \undefined \def \bfpage#1{#1}\fi
\ifx \blpage  \undefined \def \blpage #1{#1}\fi
\ifx \burl  \undefined \def \burl#1{\textsf{#1}}\fi
\ifx \doiurl  \undefined \def \doiurl#1{\url{https://doi.org/#1}}\fi
\ifx \betal  \undefined \def \betal{\textit{et al.}}\fi
\ifx \binstitute  \undefined \def \binstitute#1{#1}\fi
\ifx \binstitutionaled  \undefined \def \binstitutionaled#1{#1}\fi
\ifx \bctitle  \undefined \def \bctitle#1{#1}\fi
\ifx \beditor  \undefined \def \beditor#1{#1}\fi
\ifx \bpublisher  \undefined \def \bpublisher#1{#1}\fi
\ifx \bbtitle  \undefined \def \bbtitle#1{#1}\fi
\ifx \bedition  \undefined \def \bedition#1{#1}\fi
\ifx \bseriesno  \undefined \def \bseriesno#1{#1}\fi
\ifx \blocation  \undefined \def \blocation#1{#1}\fi
\ifx \bsertitle  \undefined \def \bsertitle#1{#1}\fi
\ifx \bsnm \undefined \def \bsnm#1{#1}\fi
\ifx \bsuffix \undefined \def \bsuffix#1{#1}\fi
\ifx \bparticle \undefined \def \bparticle#1{#1}\fi
\ifx \barticle \undefined \def \barticle#1{#1}\fi
\bibcommenthead
\ifx \bconfdate \undefined \def \bconfdate #1{#1}\fi
\ifx \botherref \undefined \def \botherref #1{#1}\fi
\ifx \url \undefined \def \url#1{\textsf{#1}}\fi
\ifx \bchapter \undefined \def \bchapter#1{#1}\fi
\ifx \bbook \undefined \def \bbook#1{#1}\fi
\ifx \bcomment \undefined \def \bcomment#1{#1}\fi
\ifx \oauthor \undefined \def \oauthor#1{#1}\fi
\ifx \citeauthoryear \undefined \def \citeauthoryear#1{#1}\fi
\ifx \endbibitem  \undefined \def \endbibitem {}\fi
\ifx \bconflocation  \undefined \def \bconflocation#1{#1}\fi
\ifx \arxivurl  \undefined \def \arxivurl#1{\textsf{#1}}\fi
\csname PreBibitemsHook\endcsname

\bibitem[\protect\citeauthoryear{Baletto and Ferrando}{2005}]{Baletto2005rmp}
\begin{barticle}
\bauthor{\bsnm{Baletto}, \binits{F.}},
\bauthor{\bsnm{Ferrando}, \binits{R.}}:
\batitle{Structural properties of nanoclusters: Energetic, thermodynamic, and kinetic effects}.
\bjtitle{Rev. Mod. Phys.}
\bvolume{77},
\bfpage{371}--\blpage{423}
(\byear{2005})
\end{barticle}
\endbibitem

\bibitem[\protect\citeauthoryear{Canestrari et~al.}{2025}]{Canestrari2025ncomms}
\begin{barticle}
\bauthor{\bsnm{Canestrari}, \binits{N.}},
\bauthor{\bsnm{Nelli}, \binits{D.}},
\bauthor{\bsnm{Ferrando}, \binits{R.}}:
\batitle{General theory for packing icosahedral shells into multi-component aggregates}.
\bjtitle{Nature Communications}
\bvolume{16},
\bfpage{1655}
(\byear{2025})
\doiurl{10.1038/s41467-025-56952-1}
\end{barticle}
\endbibitem

\bibitem[\protect\citeauthoryear{Caspar and Klug}{1962}]{Caspar1962cshs}
\begin{barticle}
\bauthor{\bsnm{Caspar}, \binits{D.L.D.}},
\bauthor{\bsnm{Klug}, \binits{A.}}:
\batitle{Physical principles in the construction of regular viruses}.
\bjtitle{Cold Spring Harbor Symposia on Quantitative Biology}
\bvolume{27},
\bfpage{1}--\blpage{24}
(\byear{1962})
\doiurl{10.1101/SQB.1962.027.001.005}
\end{barticle}
\endbibitem

\bibitem[\protect\citeauthoryear{Mackay}{1962}]{Mackay1962ac}
\begin{barticle}
\bauthor{\bsnm{Mackay}, \binits{A.L.}}:
\batitle{A dense non-crystallographic packing of equal spheres}.
\bjtitle{Acta Crystallogr.}
\bvolume{15},
\bfpage{916}--\blpage{918}
(\byear{1962})
\end{barticle}
\endbibitem

\bibitem[\protect\citeauthoryear{Harris et~al.}{1984}]{Northby1984prl}
\begin{barticle}
\bauthor{\bsnm{Harris}, \binits{I.A.}},
\bauthor{\bsnm{Kidwell}, \binits{R.S.}},
\bauthor{\bsnm{Northby}, \binits{J.A.}}:
\batitle{Structure of charged argon clusters formed in a free jet expansion}.
\bjtitle{Phys. Rev. Lett.}
\bvolume{53},
\bfpage{2390}
(\byear{1984})
\end{barticle}
\endbibitem

\bibitem[\protect\citeauthoryear{Bochicchio and Ferrando}{2010}]{Bochicchio2010nl}
\begin{barticle}
\bauthor{\bsnm{Bochicchio}, \binits{D.}},
\bauthor{\bsnm{Ferrando}, \binits{R.}}:
\batitle{Size-dependent transition to high-symmetry chiral structures in agcu, agco, agni, and auni nanoalloys}.
\bjtitle{Nano Lett.}
\bvolume{10},
\bfpage{4211}--\blpage{4216}
(\byear{2010})
\end{barticle}
\endbibitem

\bibitem[\protect\citeauthoryear{Fasce et~al.}{2026}]{AtomClusterForge}
\begin{botherref}
\oauthor{\bsnm{Fasce}, \binits{S.}},
\oauthor{\bsnm{Rossi}, \binits{M.P.}},
\oauthor{\bsnm{Nelli}, \binits{D.}},
\oauthor{\bsnm{Ferrando}, \binits{R.}}:
{AtomClusterForge}.
Zenodo
(2026).
\doiurl{10.5281/zenodo.25496253}
\end{botherref}
\endbibitem

\bibitem[\protect\citeauthoryear{Pilati and Forni}{1998}]{Pilati1998symmol}
\begin{barticle}
\bauthor{\bsnm{Pilati}, \binits{T.}},
\bauthor{\bsnm{Forni}, \binits{A.}}:
\batitle{{SYMMOL}: a program to find the maximum symmetry group in an atom cluster, given a prefixed tolerance}.
\bjtitle{Journal of Applied Crystallography}
\bvolume{31},
\bfpage{503}--\blpage{504}
(\byear{1998})
\doiurl{10.1107/S0021889898002180}
\end{barticle}
\endbibitem

\bibitem[\protect\citeauthoryear{Barcaro et~al.}{2014}]{Barcaro2014pccp}
\begin{barticle}
\bauthor{\bsnm{Barcaro}, \binits{G.}},
\bauthor{\bsnm{Sementa}, \binits{L.}},
\bauthor{\bsnm{Fortunelli}, \binits{A.}}:
\batitle{A grouping approach to homotop global optimization in alloy nanoparticles}.
\bjtitle{Phys. Chem. Chem. Phys}
\bvolume{16},
\bfpage{24256}--\blpage{24265}
(\byear{2014})
\end{barticle}
\endbibitem

\bibitem[\protect\citeauthoryear{Langlois et~al.}{2015}]{Langlois2015nl}
\begin{barticle}
\bauthor{\bsnm{Langlois}, \binits{C.}},
\bauthor{\bsnm{Benzo}, \binits{P.}},
\bauthor{\bsnm{Arenal}, \binits{R.}},
\bauthor{\bsnm{Benoit}, \binits{M.}},
\bauthor{\bsnm{Nicolai}, \binits{J.}},
\bauthor{\bsnm{Combe}, \binits{N.}},
\bauthor{\bsnm{Ponchet}, \binits{A.}},
\bauthor{\bsnm{Casanove}, \binits{M.J.}}:
\batitle{Fully crystalline faceted fe-au core-shell nanoparticles}.
\bjtitle{Nano Lett.}
\bvolume{15},
\bfpage{5075}--\blpage{5080}
(\byear{2015})
\end{barticle}
\endbibitem

\bibitem[\protect\citeauthoryear{Hjorth~Larsen et~al.}{2017}]{HjorthLarsen2017jpcm}
\begin{barticle}
\bauthor{\bsnm{Hjorth~Larsen}, \binits{A.}},
\bauthor{\bsnm{J{\o}rgen~Mortensen}, \binits{J.}},
\bauthor{\bsnm{Blomqvist}, \binits{J.}},
\bauthor{\bsnm{Castelli}, \binits{I.E.}},
\bauthor{\bsnm{Christensen}, \binits{R.}},
\bauthor{\bsnm{Du{\l}ak}, \binits{M.}},
\bauthor{\bsnm{Friis}, \binits{J.}},
\bauthor{\bsnm{Groves}, \binits{M.N.}},
\bauthor{\bsnm{Hammer}, \binits{B.}},
\bauthor{\bsnm{Hargus}, \binits{C.}},
\bauthor{\bsnm{Hermes}, \binits{E.D.}},
\bauthor{\bsnm{Jennings}, \binits{P.C.}},
\bauthor{\bsnm{Bjerre~Jensen}, \binits{P.}},
\bauthor{\bsnm{Kermode}, \binits{J.}},
\bauthor{\bsnm{Kitchin}, \binits{J.R.}},
\bauthor{\bsnm{Leonhard~Kolsbjerg}, \binits{E.}},
\bauthor{\bsnm{Kubal}, \binits{J.}},
\bauthor{\bsnm{Kaasbjerg}, \binits{K.}},
\bauthor{\bsnm{Lysgaard}, \binits{S.}},
\bauthor{\bsnm{Bergmann~Maronsson}, \binits{J.}},
\bauthor{\bsnm{Maxson}, \binits{T.}},
\bauthor{\bsnm{Olsen}, \binits{T.}},
\bauthor{\bsnm{Pastewka}, \binits{L.}},
\bauthor{\bsnm{Peterson}, \binits{A.}},
\bauthor{\bsnm{Rostgaard}, \binits{C.}},
\bauthor{\bsnm{Schi{\o}tz}, \binits{J.}},
\bauthor{\bsnm{Sch{\"u}tt}, \binits{O.}},
\bauthor{\bsnm{Strange}, \binits{M.}},
\bauthor{\bsnm{Thygesen}, \binits{K.S.}},
\bauthor{\bsnm{Vegge}, \binits{T.}},
\bauthor{\bsnm{Vilhelmsen}, \binits{L.}},
\bauthor{\bsnm{Walter}, \binits{M.}},
\bauthor{\bsnm{Zeng}, \binits{Z.}},
\bauthor{\bsnm{Jacobsen}, \binits{K.W.}}:
\batitle{The atomic simulation environment—a python library for working with atoms}.
\bjtitle{Journal of Physics: Condensed Matter}
\bvolume{29},
\bfpage{273002}
(\byear{2017})
\doiurl{10.1088/1361-648X/aa680e}
\end{barticle}
\endbibitem

\bibitem[\protect\citeauthoryear{Rahm and Erhart}{2020}]{Rahm2020joss}
\begin{botherref}
\oauthor{\bsnm{Rahm}, \binits{J.M.}},
\oauthor{\bsnm{Erhart}, \binits{P.}}:
Wulffpack: A python package for wulff constructions.
Journal of Open Source Software
\textbf{5}(45)
(2020)
\doiurl{10.21105/joss.01944}
\end{botherref}
\endbibitem

\bibitem[\protect\citeauthoryear{Thompson et~al.}{2022}]{LAMMPS2022cpc}
\begin{barticle}
\bauthor{\bsnm{Thompson}, \binits{A.P.}},
\bauthor{\bsnm{Aktulga}, \binits{H.M.}},
\bauthor{\bsnm{Berger}, \binits{R.}},
\bauthor{\bsnm{Bolintineanu}, \binits{D.S.}},
\bauthor{\bsnm{Brown}, \binits{W.M.}},
\bauthor{\bsnm{Crozier}, \binits{P.S.}},
\bauthor{\bsnm{{in 't Veld}}, \binits{P.J.}},
\bauthor{\bsnm{Kohlmeyer}, \binits{A.}},
\bauthor{\bsnm{Moore}, \binits{S.G.}},
\bauthor{\bsnm{Nguyen}, \binits{T.D.}},
\bauthor{\bsnm{Shan}, \binits{R.}},
\bauthor{\bsnm{Stevens}, \binits{M.J.}},
\bauthor{\bsnm{Tranchida}, \binits{J.}},
\bauthor{\bsnm{Trott}, \binits{C.}},
\bauthor{\bsnm{Plimpton}, \binits{S.J.}}:
\batitle{Lammps - a flexible simulation tool for particle-based materials modeling at the atomic, meso, and continuum scales}.
\bjtitle{Computer Physics Communications}
\bvolume{271},
\bfpage{108171}
(\byear{2022})
\doiurl{10.1016/j.cpc.2021.108171}
\end{barticle}
\endbibitem

\bibitem[\protect\citeauthoryear{Hanson et~al.}{2013}]{Hanson2013jmol}
\begin{barticle}
\bauthor{\bsnm{Hanson}, \binits{R.M.}},
\bauthor{\bsnm{Prilusky}, \binits{J.}},
\bauthor{\bsnm{Zhou}, \binits{R.}},
\bauthor{\bsnm{Nakane}, \binits{T.}},
\bauthor{\bsnm{Sussman}, \binits{J.L.}}:
\batitle{{JSmol} and the next-generation web-based representation of {3D} molecular structure as applied to {Proteopedia}}.
\bjtitle{Israel Journal of Chemistry}
\bvolume{53}(\bissue{3-4}),
\bfpage{207}--\blpage{216}
(\byear{2013})
\doiurl{10.1002/ijch.201300024}
\end{barticle}
\endbibitem

\bibitem[\protect\citeauthoryear{Beruski and Vidal}{2014}]{Beruski2014jcc}
\begin{barticle}
\bauthor{\bsnm{Beruski}, \binits{O.}},
\bauthor{\bsnm{Vidal}, \binits{L.N.}}:
\batitle{Algorithms for computer detection of symmetry elements in molecular systems}.
\bjtitle{J. Comput. Chem.}
\bvolume{35},
\bfpage{290}--\blpage{299}
(\byear{2014})
\doiurl{10.1002/jcc.23493}
\end{barticle}
\endbibitem

\bibitem[\protect\citeauthoryear{Ong et~al.}{2013}]{Ong2013pymatgen}
\begin{barticle}
\bauthor{\bsnm{Ong}, \binits{S.P.}},
\bauthor{\bsnm{Richards}, \binits{W.D.}},
\bauthor{\bsnm{Jain}, \binits{A.}},
\bauthor{\bsnm{Hautier}, \binits{G.}},
\bauthor{\bsnm{Kocher}, \binits{M.}},
\bauthor{\bsnm{Cholia}, \binits{S.}},
\bauthor{\bsnm{Gunter}, \binits{D.}},
\bauthor{\bsnm{Chevrier}, \binits{V.L.}},
\bauthor{\bsnm{Persson}, \binits{K.A.}},
\bauthor{\bsnm{Ceder}, \binits{G.}}:
\batitle{Python materials genomics (pymatgen): A robust, open-source python library for materials analysis}.
\bjtitle{Comput. Mater. Sci.}
\bvolume{68},
\bfpage{314}--\blpage{319}
(\byear{2013})
\doiurl{10.1016/j.commatsci.2012.10.028}
\end{barticle}
\endbibitem

\bibitem[\protect\citeauthoryear{Bergman et~al.}{1957}]{Bergman1957ac}
\begin{barticle}
\bauthor{\bsnm{Bergman}, \binits{G.}},
\bauthor{\bsnm{Waugh}, \binits{J.L.T.}},
\bauthor{\bsnm{Pauling}, \binits{L.}}:
\batitle{The crystal structure of the metallic phase mg$_{32}$(a1, zn)$_{49}$}.
\bjtitle{Acta Cryst.}
\bvolume{10},
\bfpage{254}
(\byear{1957})
\end{barticle}
\endbibitem

\bibitem[\protect\citeauthoryear{Rossi et~al.}{2004}]{Rossi2004prl}
\begin{barticle}
\bauthor{\bsnm{Rossi}, \binits{G.}},
\bauthor{\bsnm{Rapallo}, \binits{A.}},
\bauthor{\bsnm{Mottet}, \binits{C.}},
\bauthor{\bsnm{Fortunelli}, \binits{A.}},
\bauthor{\bsnm{Baletto}, \binits{F.}},
\bauthor{\bsnm{Ferrando}, \binits{R.}}:
\batitle{Magic polyicosahedral core-shell clusters}.
\bjtitle{Phys. Rev. Lett.}
\bvolume{93},
\bfpage{105503}
(\byear{2004})
\end{barticle}
\endbibitem

\bibitem[\protect\citeauthoryear{de~Nijs et~al.}{2015}]{deNijs2015natphys}
\begin{barticle}
\bauthor{\bsnm{Nijs}, \binits{B.}},
\bauthor{\bsnm{Dussi}, \binits{S.}},
\bauthor{\bsnm{Smallenburg}, \binits{F.}},
\bauthor{\bsnm{Meeldijk}, \binits{J.D.}},
\bauthor{\bsnm{Groenendijk}, \binits{D.J.}},
\bauthor{\bsnm{Filion}, \binits{L.}},
\bauthor{\bsnm{Imhof}, \binits{A.}},
\bauthor{\bsnm{Blaaderen}, \binits{A.}},
\bauthor{\bsnm{Dijkstra}, \binits{M.}}:
\batitle{Entropy-driven formation of large icosahedral colloidal clusters by spherical confinement}.
\bjtitle{Nature Materials}
\bvolume{14},
\bfpage{56}--\blpage{60}
(\byear{2015})
\doiurl{10.1038/nmat4072}
\end{barticle}
\endbibitem

\bibitem[\protect\citeauthoryear{Wang et~al.}{2018}]{Wang2018ncomms}
\begin{barticle}
\bauthor{\bsnm{Wang}, \binits{J.}},
\bauthor{\bsnm{Mbah}, \binits{C.F.}},
\bauthor{\bsnm{Przybilla}, \binits{T.}},
\bauthor{\bsnm{Apeleo~Zubiri}, \binits{B.}},
\bauthor{\bsnm{Spiecker}, \binits{E.}},
\bauthor{\bsnm{Engel}, \binits{M.}},
\bauthor{\bsnm{Vogel}, \binits{N.}}:
\batitle{Magic number colloidal clusters as minimum free energy structures}.
\bjtitle{Nature Communications}
\bvolume{9},
\bfpage{5259}
(\byear{2018})
\doiurl{10.1038/s41467-018-07600-4}
\end{barticle}
\endbibitem

\bibitem[\protect\citeauthoryear{Wang et~al.}{2019}]{Wang2019acsnano}
\begin{barticle}
\bauthor{\bsnm{Wang}, \binits{J.}},
\bauthor{\bsnm{Mbah}, \binits{C.F.}},
\bauthor{\bsnm{Przybilla}, \binits{T.}},
\bauthor{\bsnm{Englisch}, \binits{S.}},
\bauthor{\bsnm{Spiecker}, \binits{E.}},
\bauthor{\bsnm{Engel}, \binits{M.}},
\bauthor{\bsnm{Vogel}, \binits{N.}}:
\batitle{Free energy landscape of colloidal clusters in spherical confinement}.
\bjtitle{ACS Nano}
\bvolume{13},
\bfpage{9005}--\blpage{9015}
(\byear{2019})
\doiurl{10.1021/acsnano.9b03039}
\end{barticle}
\endbibitem

\bibitem[\protect\citeauthoryear{Chen et~al.}{2021}]{Chen2021natphys}
\begin{barticle}
\bauthor{\bsnm{Chen}, \binits{Y.}},
\bauthor{\bsnm{Yao}, \binits{Z.}},
\bauthor{\bsnm{Tang}, \binits{S.}},
\bauthor{\bsnm{Tong}, \binits{H.}},
\bauthor{\bsnm{Yanagishima}, \binits{T.}},
\bauthor{\bsnm{Tanaka}, \binits{H.}},
\bauthor{\bsnm{Tan}, \binits{P.}}:
\batitle{Morphology selection kinetics of crystallization in a sphere}.
\bjtitle{Nature Physics}
\bvolume{17},
\bfpage{121}--\blpage{127}
(\byear{2021})
\doiurl{10.1038/s41567-020-0991-9}
\end{barticle}
\endbibitem

\bibitem[\protect\citeauthoryear{Lee and Glotzer}{2022}]{Lee2022ncomms}
\begin{barticle}
\bauthor{\bsnm{Lee}, \binits{S.}},
\bauthor{\bsnm{Glotzer}, \binits{S.C.}}:
\batitle{Entropically engineered formation of fivefold and icosahedral twinned clusters of colloidal shapes}.
\bjtitle{Nature Communications}
\bvolume{13},
\bfpage{7362}
(\byear{2022})
\doiurl{10.1038/s41467-022-34891-5}
\end{barticle}
\endbibitem

\bibitem[\protect\citeauthoryear{Fowler and Manolopoulos}{1995}]{Fowler1995atlas}
\begin{bbook}
\bauthor{\bsnm{Fowler}, \binits{P.W.}},
\bauthor{\bsnm{Manolopoulos}, \binits{D.E.}}:
\bbtitle{An Atlas of Fullerenes}.
\bpublisher{Clarendon Press},
\blocation{Oxford}
(\byear{1995})
\end{bbook}
\endbibitem

\bibitem[\protect\citeauthoryear{Kroto et~al.}{1985}]{Kroto1985nature}
\begin{barticle}
\bauthor{\bsnm{Kroto}, \binits{H.W.}},
\bauthor{\bsnm{Heath}, \binits{J.R.}},
\bauthor{\bsnm{O'Brien}, \binits{S.C.}},
\bauthor{\bsnm{Curl}, \binits{R.F.}},
\bauthor{\bsnm{Smalley}, \binits{R.E.}}:
\batitle{C60: Buckminsterfullerene}.
\bjtitle{Nature}
\bvolume{318},
\bfpage{162}--\blpage{163}
(\byear{1985})
\doiurl{10.1038/318162a0}
\end{barticle}
\endbibitem

\bibitem[\protect\citeauthoryear{Chui et~al.}{2007}]{Chui2007prb}
\begin{barticle}
\bauthor{\bsnm{Chui}, \binits{Y.H.}},
\bauthor{\bsnm{Grochola}, \binits{G.}},
\bauthor{\bsnm{Snook}, \binits{I.K.}},
\bauthor{\bsnm{Russo}, \binits{S.P.}}:
\batitle{Molecular dynamics investigation of the structural and thermodynamic properties of gold nanoclusters of different morphologies}.
\bjtitle{Phys. Rev. B}
\bvolume{75},
\bfpage{033404}
(\byear{2007})
\doiurl{10.1103/PhysRevB.75.033404}
\end{barticle}
\endbibitem

\bibitem[\protect\citeauthoryear{Barnard et~al.}{2008}]{Barnard2008jpcc}
\begin{barticle}
\bauthor{\bsnm{Barnard}, \binits{A.S.}},
\bauthor{\bsnm{Opletal}, \binits{G.}},
\bauthor{\bsnm{Snook}, \binits{I.K.}},
\bauthor{\bsnm{Russo}, \binits{S.P.}}:
\batitle{Ideality versus reality: Emergence of the chui icosahedron}.
\bjtitle{J. Phys. Chem. C}
\bvolume{112},
\bfpage{14848}--\blpage{14852}
(\byear{2008})
\end{barticle}
\endbibitem

\bibitem[\protect\citeauthoryear{Ino}{1969}]{Ino1969}
\begin{barticle}
\bauthor{\bsnm{Ino}, \binits{S.}}:
\batitle{Stability of multiply-twinned particles}.
\bjtitle{J. Phys. Soc. Jpn.}
\bvolume{27},
\bfpage{941}--\blpage{953}
(\byear{1969})
\end{barticle}
\endbibitem

\bibitem[\protect\citeauthoryear{Howie and Marks}{1984}]{Marks1984}
\begin{barticle}
\bauthor{\bsnm{Howie}, \binits{A.}},
\bauthor{\bsnm{Marks}, \binits{L.D.}}:
\batitle{Elastic strains and the energy balance for multiply twinned particles}.
\bjtitle{Phil. Mag. A}
\bvolume{49},
\bfpage{95}--\blpage{109}
(\byear{1984})
\end{barticle}
\endbibitem

\bibitem[\protect\citeauthoryear{Marks}{1994}]{Marks1994rpp}
\begin{barticle}
\bauthor{\bsnm{Marks}, \binits{L.D.}}:
\batitle{Experimental studies of small-particle structures}.
\bjtitle{Rep. Prog. Phys.}
\bvolume{57},
\bfpage{603}--\blpage{649}
(\byear{1994})
\end{barticle}
\endbibitem

\bibitem[\protect\citeauthoryear{Baletto and Ferrando}{2001}]{Baletto2001ss}
\begin{barticle}
\bauthor{\bsnm{Baletto}, \binits{F.}},
\bauthor{\bsnm{Ferrando}, \binits{R.}}:
\batitle{Island adsorption and adatom diffusion on 3d non-crystalline silver nanoclusters}.
\bjtitle{Surf. Sci.}
\bvolume{490},
\bfpage{361}
(\byear{2001})
\end{barticle}
\endbibitem

\bibitem[\protect\citeauthoryear{Baletto et~al.}{2002}]{Baletto2002jcp}
\begin{barticle}
\bauthor{\bsnm{Baletto}, \binits{F.}},
\bauthor{\bsnm{Ferrando}, \binits{R.}},
\bauthor{\bsnm{Fortunelli}, \binits{A.}},
\bauthor{\bsnm{Montalenti}, \binits{F.}},
\bauthor{\bsnm{Mottet}, \binits{C.}}:
\batitle{Crossover among structural motifs in transition and noble-metal clusters}.
\bjtitle{J. Chem. Phys.}
\bvolume{116},
\bfpage{3856}
(\byear{2002})
\end{barticle}
\endbibitem

\bibitem[\protect\citeauthoryear{Settem et~al.}{2022}]{Settem2022am}
\begin{barticle}
\bauthor{\bsnm{Settem}, \binits{M.}},
\bauthor{\bsnm{Kumar}, \binits{P.}},
\bauthor{\bsnm{Adlakha}, \binits{I.}},
\bauthor{\bsnm{Kanjarla}, \binits{A.K.}}:
\batitle{Surface reconstruction in core@shell nanoalloys: Interplay between size and strain}.
\bjtitle{Acta Materialia}
\bvolume{234},
\bfpage{118038}
(\byear{2022})
\doiurl{10.1016/j.actamat.2022.118038}
\end{barticle}
\endbibitem

\bibitem[\protect\citeauthoryear{Wulff}{1901}]{Wulff1901}
\begin{barticle}
\bauthor{\bsnm{Wulff}, \binits{G.}}:
\batitle{Xxv. zur frage der geschwindigkeit des wachsthums und der aufl{\"o}sung der krystallfl{\"a}chen}.
\bjtitle{Z. Krist.}
\bvolume{34}(\bissue{1}),
\bfpage{449}--\blpage{530}
(\byear{1901})
\end{barticle}
\endbibitem

\bibitem[\protect\citeauthoryear{Ringe et~al.}{2013}]{Ringe2013jpcc}
\begin{barticle}
\bauthor{\bsnm{Ringe}, \binits{E.}},
\bauthor{\bsnm{Duyne}, \binits{R.P.V.}},
\bauthor{\bsnm{Marks}, \binits{L.D.}}:
\batitle{Kinetic and thermodynamic modified wulff constructions for twinned nanoparticles}.
\bjtitle{J. Phys. Chem. C}
\bvolume{117},
\bfpage{15859}--\blpage{15870}
(\byear{2013})
\end{barticle}
\endbibitem

\bibitem[\protect\citeauthoryear{Vitos et~al.}{1998}]{Vitos1998ss}
\begin{barticle}
\bauthor{\bsnm{Vitos}, \binits{L.}},
\bauthor{\bsnm{Rubana}, \binits{A.V.}},
\bauthor{\bsnm{Skrivera}, \binits{H.L.}},
\bauthor{\bsnm{Koll\'ar}, \binits{J.}}:
\batitle{The surface energy of metals}.
\bjtitle{Surface Science}
\bvolume{411}(\bissue{1}),
\bfpage{186}--\blpage{202}
(\byear{1998})
\doiurl{10.1016/S0039-6028(98)00363-X}
\end{barticle}
\endbibitem

\bibitem[\protect\citeauthoryear{Li et~al.}{2003}]{Li2003science}
\begin{barticle}
\bauthor{\bsnm{Li}, \binits{J.}},
\bauthor{\bsnm{Li}, \binits{X.}},
\bauthor{\bsnm{Zhai}, \binits{H.-J.}},
\bauthor{\bsnm{Wang}, \binits{L.-S.}}:
\batitle{Au$_{20}$: A tetrahedral cluster}.
\bjtitle{Science}
\bvolume{299},
\bfpage{864}--\blpage{867}
(\byear{2003})
\end{barticle}
\endbibitem

\bibitem[\protect\citeauthoryear{Gruene et~al.}{2008}]{Gruene2008science}
\begin{barticle}
\bauthor{\bsnm{Gruene}, \binits{P.}},
\bauthor{\bsnm{Rayner}, \binits{D.M.}},
\bauthor{\bsnm{Redlich}, \binits{B.}},
\bauthor{\bsnm{Meer}, \binits{A.F.G.}},
\bauthor{\bsnm{Lyon}, \binits{J.T.}},
\bauthor{\bsnm{Meijer}, \binits{G.}},
\bauthor{\bsnm{Fielicke}, \binits{A.}}:
\batitle{Structures of neutral {Au$_7$}, {Au$_{19}$}, and {Au$_{20}$} clusters in the gas phase}.
\bjtitle{Science}
\bvolume{321},
\bfpage{674}--\blpage{676}
(\byear{2008})
\end{barticle}
\endbibitem

\bibitem[\protect\citeauthoryear{Xia et~al.}{2021}]{Xia2021ncomms}
\begin{barticle}
\bauthor{\bsnm{Xia}, \binits{Y.}},
\bauthor{\bsnm{Nelli}, \binits{D.}},
\bauthor{\bsnm{Ferrando}, \binits{R.}},
\bauthor{\bsnm{Yuan}, \binits{J.}},
\bauthor{\bsnm{Li}, \binits{Z.Y.}}:
\batitle{Shape control of size-selected naked platinum nanocrystals}.
\bjtitle{Nature Communications}
\bvolume{12},
\bfpage{3019}
(\byear{2021})
\end{barticle}
\endbibitem

\bibitem[\protect\citeauthoryear{Wang et~al.}{2013}]{Wang2013nanolett}
\begin{barticle}
\bauthor{\bsnm{Wang}, \binits{Y.}},
\bauthor{\bsnm{Xie}, \binits{S.}},
\bauthor{\bsnm{Liu}, \binits{J.}},
\bauthor{\bsnm{Park}, \binits{J.}},
\bauthor{\bsnm{Huang}, \binits{C.Z.}},
\bauthor{\bsnm{Xia}, \binits{Y.}}:
\batitle{Shape-controlled synthesis of palladium nanocrystals: A mechanistic understanding of the evolution from octahedrons to tetrahedrons}.
\bjtitle{Nano Letters}
\bvolume{13},
\bfpage{2276}--\blpage{2281}
(\byear{2013})
\doiurl{10.1021/nl400893p}
\end{barticle}
\endbibitem

\bibitem[\protect\citeauthoryear{Roncaglia and Ferrando}{2024}]{Roncaglia2024jpca}
\begin{barticle}
\bauthor{\bsnm{Roncaglia}, \binits{C.}},
\bauthor{\bsnm{Ferrando}, \binits{R.}}:
\batitle{Tetrahedral clusters stabilized by alloying}.
\bjtitle{The Journal of Physical Chemistry A}
\bvolume{128},
\bfpage{89}--\blpage{96}
(\byear{2024})
\doiurl{10.1021/acs.jpca.3c06033}
\end{barticle}
\endbibitem

\bibitem[\protect\citeauthoryear{Zhao et~al.}{2016}]{Zhao2016ascnano}
\begin{barticle}
\bauthor{\bsnm{Zhao}, \binits{J.}},
\bauthor{\bsnm{Baibuz}, \binits{E.}},
\bauthor{\bsnm{Vernieres}, \binits{J.}},
\bauthor{\bsnm{Grammatikopoulos}, \binits{P.}},
\bauthor{\bsnm{Jansson}, \binits{V.}},
\bauthor{\bsnm{Nagel}, \binits{M.}},
\bauthor{\bsnm{Steinhauer}, \binits{S.}},
\bauthor{\bsnm{Sowwan}, \binits{M.}},
\bauthor{\bsnm{Kuronen}, \binits{A.}},
\bauthor{\bsnm{Nordlund}, \binits{K.}},
\bauthor{\bsnm{Djurabekova}, \binits{F.}}:
\batitle{Formation mechanism of fe nanocubes by magnetron sputtering inert gas condensation}.
\bjtitle{ACS Nano}
\bvolume{10}(\bissue{4}),
\bfpage{4684}--\blpage{4694}
(\byear{2016})
\end{barticle}
\endbibitem

\bibitem[\protect\citeauthoryear{Vernieres et~al.}{2019}]{Vernieres2019as}
\begin{barticle}
\bauthor{\bsnm{Vernieres}, \binits{J.}},
\bauthor{\bsnm{Steinhauer}, \binits{S.}},
\bauthor{\bsnm{Zhao}, \binits{J.}},
\bauthor{\bsnm{Grammatikopoulos}, \binits{P.}},
\bauthor{\bsnm{Ferrando}, \binits{R.}},
\bauthor{\bsnm{Nordlund}, \binits{K.}},
\bauthor{\bsnm{Djurabekova}, \binits{F.}},
\bauthor{\bsnm{Sowwan}, \binits{M.}}:
\batitle{Site-specific wetting of iron nanocubes by gold atoms in gas-phase synthesis}.
\bjtitle{Advanced Science}
\bvolume{6}(\bissue{13}),
\bfpage{1900447}
(\byear{2019})
\end{barticle}
\endbibitem

\bibitem[\protect\citeauthoryear{Nelli et~al.}{2020}]{Nelli2020nanoscale}
\begin{barticle}
\bauthor{\bsnm{Nelli}, \binits{D.}},
\bauthor{\bsnm{Rossi}, \binits{G.}},
\bauthor{\bsnm{Wang}, \binits{Z.}},
\bauthor{\bsnm{Palmer}, \binits{R.E.}},
\bauthor{\bsnm{Ferrando}, \binits{R.}}:
\batitle{Structure and orientation effects in the coalescence of au clusters}.
\bjtitle{Nanoscale}
\bvolume{12},
\bfpage{7688}--\blpage{7699}
(\byear{2020})
\doiurl{10.1039/c9nr10163b}
\end{barticle}
\endbibitem

\end{thebibliography}

\end{document}